\documentclass[aps,
  amsmath,amssymb,
  superscriptaddress,
  twocolumn,
  showkeys
]{revtex4-2}
\usepackage{graphicx}
\usepackage{bm}
\usepackage{xcolor}
\usepackage{ulem}

\usepackage[colorlinks=true, linkcolor=blue, citecolor=blue, urlcolor=blue]{hyperref}
\usepackage[markup=underlined]{changes}
\usepackage{physics}
\usepackage{booktabs}
\usepackage{mathtools}
\usepackage{orcidlink}
\usepackage{gensymb}
\usepackage{kotex}

\graphicspath{{figures/}}

\newcommand{\apctpadd}{Asia Pacific Center for Theoretical Physics, Pohang, Gyeongbuk, 37673, Republic of Korea}
\newcommand{\postechadd}{Department of Physics, Pohang University of Science and Technology, Pohang, Gyeongbuk 37673, Republic of Korea}

\begin{document}

\title{Chirality-selective boundary modes of topological altermagnons in a Su--Schrieffer--Heeger square lattice}

\author{Changhyeok Kim\orcidlink{0009-0007-5173-5946}}
\affiliation{Department of Physics, Pukyong National University, Busan 48513, Republic of Korea}

\author{Kyoung-Min Kim\orcidlink{0000-0003-2468-3152}}
\email{kyoungmin.kim@apctp.org}
\affiliation{\apctpadd}
\affiliation{\postechadd}

\author{Hee Chul Park\orcidlink{0000-0003-2064-1481}}
\email{hcpark@pknu.ac.kr}
\affiliation{Department of Physics, Pukyong National University, Busan 48513, Republic of Korea}
\affiliation{Center for Trapped Ion Quantum Science, Institute for Basic Science (IBS), Daejeon 34126, Republic of Korea}

\date{\today}

\begin{abstract}
Magnons in altermagnets, or ``altermagnons,'' have chirality-split bands, so that magnons of a chosen chirality can be selected. For topological boundary modes to share this advantage, the boundary must be chirality-selective, hosting a single chirality at each energy. Here we realize topological altermagnons by introducing a two-dimensional Su--Schrieffer--Heeger dimerization into a square-lattice altermagnet, and determine which of their boundaries are chirality-selective. The dimerization tunes the sign and magnitude of the $d$-wave magnon splitting and, when the intercell exchange dominates and the bulk is gapped, yields a topological phase in which each chirality sector forms an obstructed atomic limit with in-gap edge and corner modes. Edges and corners facing the lattice diagonals can be chirality-selective, whereas those aligned with the lattice axes are forced by symmetry to host both chiralities. Invariants that ignore chirality, such as the second Stiefel--Whitney number, miss this phase, so that chirality-resolved invariants are required to diagnose it.
\end{abstract}

\maketitle

\section*{Introduction}
\label{sec:intro}

Magnons carry spin angular momentum without charge transport, enabling spin transport free of Joule heating. Techniques for controlling magnons are therefore expected to play a central role in the development of information technologies based on magnetic materials \cite{chumak2015}. To realize this potential, extensive studies have been carried out on ferromagnets \cite{chumak2015,pirro2021} and antiferromagnets \cite{baltz2018,jungwirth2016}, each with its own advantages and drawbacks. Magnons hosted by ferromagnets carry a single chirality and can therefore be selected, but their typically GHz-scale response limits their use in ultrafast device applications. Antiferromagnetic magnons respond fast, but symmetry enforces the degeneracy of the chirality bands \cite{keffer1952,baltz2018,cheng2016,zyuzin2016}. Recently, altermagnets have attracted attention as materials that combine the advantages of both.
Altermagnets respond as fast as antiferromagnets while breaking the symmetry that enforces the chirality-band degeneracy, allowing spin currents to be selected \cite{smejkal2022a,smejkal2022b}. Studies of \textit{altermagnons} --- magnons in altermagnets --- have accordingly been active over the past few years. Chiral magnon splitting was predicted in RuO$_2$ \cite{smejkal2023magnon}, observed by neutron scattering in MnTe and hematite, and recently extended to metallic CrSb \cite{mnteINS2024,sun2025hematite,crsbmagnon2026}. 

\begin{figure}[tbp]
\centering
\includegraphics[width=0.8\linewidth]{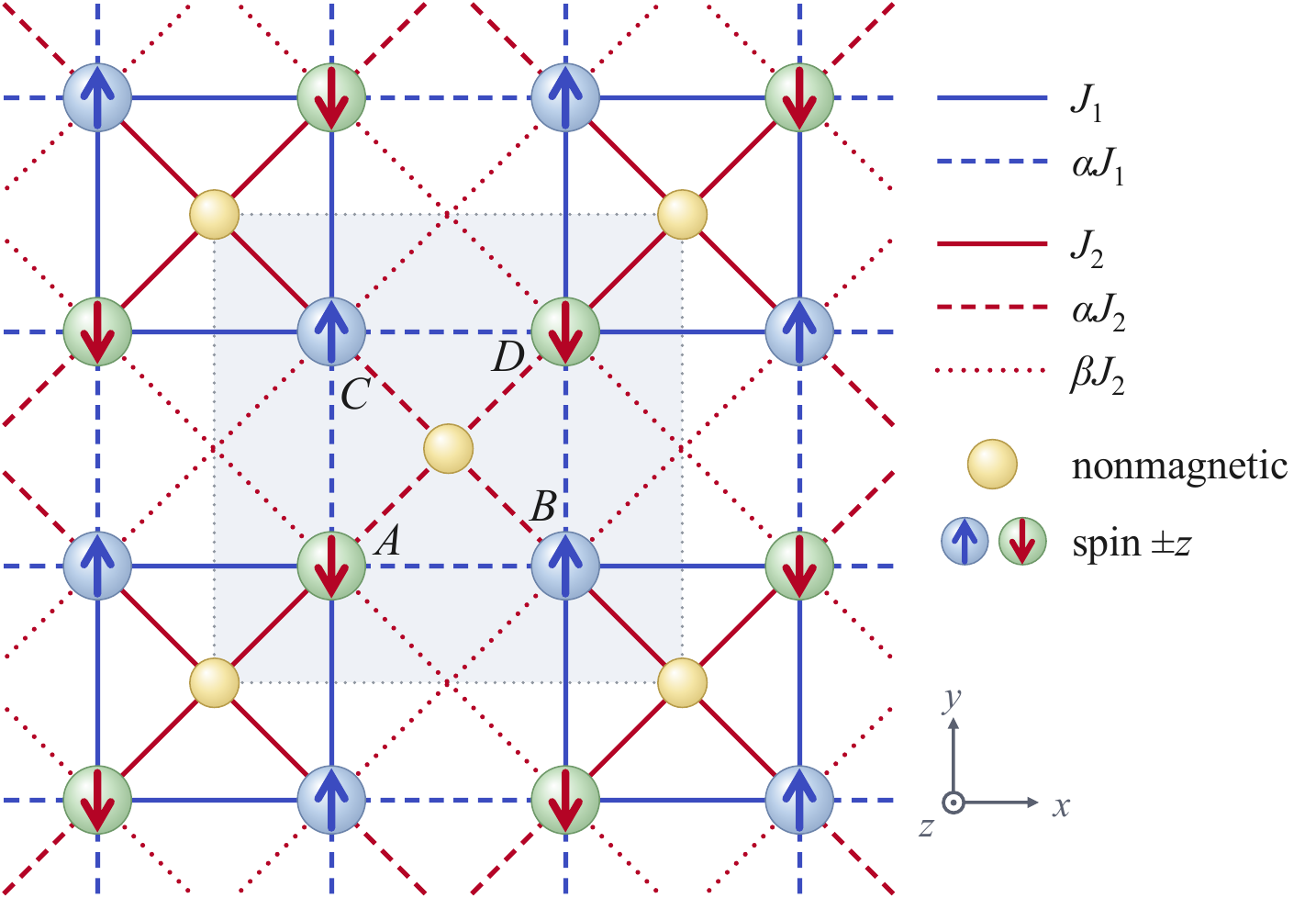}

\caption{
\textbf{Su--Schrieffer--Heeger (SSH)-dimerized altermagnet.} The symbols $A$, $B$, $C$, and $D$ denote the four magnetic sublattice sites in a unit cell (shaded square).
Line colors and styles distinguish five exchange interactions between these moments: the intercell nearest-neighbor (NN) antiferromagnetic (AFM) interaction ($J_1$, blue solid), the intracell NN AFM interaction ($\alpha J_1$, blue dashed), the intercell next-nearest-neighbor (NNN) ferromagnetic (FM) interaction along the diagonals ($J_2$, red solid), the intracell NNN FM interaction ($\alpha J_2$, red dashed), and the NNN FM cross-coupling that links neighboring unit cells in a crossed pattern ($\beta J_2$, red dotted).
The yellow spheres denote nonmagnetic sites inherited from the Brekke--Brataas--Sudb{\o} (BBS) schematic and are not dynamical sites of the spin Hamiltonian. Arrows indicate the collinear spin directions; the moments on $A$ and $D$ are antiparallel to those on $B$ and $C$.
}
\label{fig:model}
\end{figure}

Topological magnons have drawn attention as another key ingredient for magnon-based information technology. 
Because magnons are readily scattered by disorder and defects, their transport channels are easily disrupted \cite{keagy2025}. Topological magnons, by contrast, can possess transport channels that are robust against perturbations preserving the protecting symmetries and the bulk gap. Active research is under way to exploit this robustness. Alongside theoretical developments on Chern bands and boundary modes \cite{shindou2013,mook2014,mcclarty2022}, the magnon Hall effect was observed in an insulating ferromagnet \cite{onose2010} and topological magnon bands were mapped by neutron scattering \cite{chisnell2015, chen2018cri3}; magnon edge states were then directly observed in monolayer CrI$_3$ \cite{zhang2026magnonedge}, and the field has been extended to higher-order topology with corner and hinge states \cite{hirosawa2020,mook2021hinge}. In particular, in the moir\'e magnetism of twisted bilayer CrI$_3$, higher-order topological magnon insulator phases appear without noncollinear order or antisymmetric interactions, demonstrating that topology can be induced in magnons by lattice engineering alone \cite{kim2022moire, Kim2024}. In this context, it is natural to envision topological altermagnons. Such altermagnons would be equipped with the advantages of both ferromagnets and antiferromagnets---fast, spin-current selective---alongside potentially enhanced robustness owing to nontrivial band topology.

Attempts to implant topology into altermagnons have already proceeded along several routes, such as lifting the residual degeneracy with the Dzyaloshinskii--Moriya interaction (DMI) and external magnetic fields to obtain Chern bands and thermal Hall responses \cite{khatua2025}, breaking the symmetry of next-nearest-neighbor exchange to create Weyl and nodal-line magnons without DMI \cite{zhang2024altermagnon}, constructing second-order topological magnon insulators with corner and hinge states \cite{guo2025hoti}, or coupling magnons to phonons \cite{bendin2026}. In Ref.~\cite{guo2025hoti}, magnon corner states of a honeycomb altermagnet monolayer arise from a bond dimerization analogous to the two-dimensional Su--Schrieffer--Heeger (SSH) model, and antiferromagnetic interlayer coupling extends them to hinge states. Apart from this example, the SSH dimerization~\cite{su1979}, the simplest lattice mechanism for generating topological band structures, has been studied mainly in electronic altermagnets~\cite{sorn2025,chen2026ssh,feng2026ssh} and, for magnons, in conventional ferromagnets~\cite{li2021magnonssh}. Two questions remain open: how the dimerization affects the $d$-wave chirality splitting itself, and how the chirality of the resulting boundary modes depends on the boundary orientation.

Here, we construct a magnon lattice by introducing a two-dimensional SSH-type dimerization into the square-lattice altermagnet model of Brekke--Brataas--Sudb{\o} (BBS) \cite{brekke2023}. This model retains a $d_{xy}$-wave chirality splitting with mirror-protected nodal lines even under the dimerization, and the dimerization tunes the sign and magnitude of the splitting. On the topological side, in-gap edge modes appear in finite geometries when the intercell exchange dominates the intracell one and the bulk is gapped. Diagnosing each chirality sector separately, we show that the nontrivial phase is an obstructed atomic limit (OAL)~\cite{bradlyn2017} with quantized Wannier centers displaced relative to an intracell atomic-limit reference. Combining the sector bulk invariant with ribbon spectra, real-space mode profiles, and a broad parameter survey, we find in-gap edge modes throughout the sampled gapped OAL regime for the specified termination. We further show that the spin-group symmetry fixing the nodal lines of the bulk splitting also governs the chirality of these boundary modes. Boundaries facing the lattice diagonals can carry a single chirality at each energy, as we find for the edges of a diamond-shaped sample and the corners of a square sample, whereas boundaries facing the coordinate axes host both chiralities. Finally, full-band diagnostics such as the second Stiefel--Whitney number and the nested Wilson loop cannot detect this phase, because the two chirality sectors carry identical Zak phases. These findings establish the 2D-SSH BBS model as a $d$-wave altermagnet hosting OAL topological boundary modes.

\section*{Results}

\subsection*{Interaction-selective magnon model}
\label{sec:model}

We introduce the SSH dimerization~\cite{su1979} into the BBS lattice model of an altermagnet~\cite{brekke2023}. The resulting spin Hamiltonian reads
\begin{align}
H = H_{J_1} + H_{\alpha J_1} + H_{J_2} + H_{\alpha J_2} + H_{\beta J_2} + H_{K_z},
\label{eq:Hspin}
\end{align}
where each component is given by
\begin{equation}\begin{aligned}
H_{J_1} = &\; J_1\sum_{i,j}\big(
  \mathbf{S}^A_{i,j}\!\cdot\!\mathbf{S}^B_{i-1,j}
 +\mathbf{S}^A_{i,j}\!\cdot\!\mathbf{S}^C_{i,j-1}
 \\
 &\; +\mathbf{S}^C_{i,j}\!\cdot\!\mathbf{S}^D_{i-1,j}
 +\mathbf{S}^B_{i,j}\!\cdot\!\mathbf{S}^D_{i,j-1}\big), \\
H_{\alpha J_1} = &\; \alpha J_1\sum_{i,j}\big(
  \mathbf{S}^A_{i,j}\!\cdot\!\mathbf{S}^B_{i,j}
 +\mathbf{S}^A_{i,j}\!\cdot\!\mathbf{S}^C_{i,j} \\
 &\; +\mathbf{S}^C_{i,j}\!\cdot\!\mathbf{S}^D_{i,j}
 +\mathbf{S}^B_{i,j}\!\cdot\!\mathbf{S}^D_{i,j}\big), \\
H_{J_2} = &\; -J_2\sum_{i,j}\big(
  \mathbf{S}^A_{i,j}\!\cdot\!\mathbf{S}^D_{i-1,j-1}
 +\mathbf{S}^B_{i,j}\!\cdot\!\mathbf{S}^C_{i+1,j-1}\big), \\
H_{\alpha J_2} = &\; -\alpha J_2\sum_{i,j}\big(
  \mathbf{S}^A_{i,j}\!\cdot\!\mathbf{S}^D_{i,j}
 +\mathbf{S}^B_{i,j}\!\cdot\!\mathbf{S}^C_{i,j}\big), \\
H_{\beta J_2} = &\; -\beta J_2\sum_{i,j}\big(
  \mathbf{S}^A_{i,j}\!\cdot\!\mathbf{S}^D_{i-1,j}
 +\mathbf{S}^A_{i,j}\!\cdot\!\mathbf{S}^D_{i,j-1} \\
 & \; +\mathbf{S}^B_{i,j}\!\cdot\!\mathbf{S}^C_{i,j-1}
 +\mathbf{S}^B_{i,j}\!\cdot\!\mathbf{S}^C_{i+1,j}\big), \\
H_{K_z} = &\; -K_z \sum_{i,j} \sum_{X \in \{A,B,C,D\}}
\left(S^{X,z}_{i,j}\right)^2.
\label{eq:families}
\end{aligned}
\end{equation}
The operator $\mathbf{S}^X_{i,j}$ represents the spin on sublattice $X = A, B, C, D$ in the unit cell $(i,j)$; 
we set the spin quantum number to $S = 1$ throughout. The parameter $J_1$ represents nearest-neighbor antiferromagnetic (AFM) interactions, whereas $J_2$ represents next-nearest-neighbor ferromagnetic (FM) interactions. The dimerization $\alpha$ sets the ratio of the intracell coupling to the intercell coupling (for both FM and AFM types), while $\beta$ sets the relative strength of the intercell cross-coupling that links neighboring unit cells in a crossed pattern. This $\beta$ term controls the sublattice-dependent exchange anisotropy responsible for lifting the symmetry-enforced magnon degeneracy in the parent BBS model. The parameter $K_z$ sets the strength of the easy-axis anisotropy along $z$. The full set of exchange interactions is depicted in Fig.~\ref{fig:model}.

The classical ground state of this system is a N\'eel-type AFM order with all moments pointing along the out-of-plane $z$ direction,
\begin{equation} \label{eq:gr_st}
S^{A,z}_{i,j} = S^{D,z}_{i,j} = -S, \qquad S^{B,z}_{i,j} = S^{C,z}_{i,j} = +S.
\end{equation}
To obtain an effective magnon Hamiltonian, we conduct a Holstein--Primakoff (HP) transformation~\cite{holstein1940} about this AFM ground state (see the Methods section). The resulting bosonic Bogoliubov--de Gennes (BdG) Hamiltonian is given by
\begin{equation}
\begin{aligned}
H_\mathrm{mag.} = &\; \tfrac12\sum_{\mathbf k}\Psi_{\mathbf k}^\dagger
\mathcal H_{\mathrm{BdG}}(\mathbf k)\Psi_{\mathbf k}, \\
\mathcal H_{\mathrm{BdG}}(\mathbf k) = & \; \begin{pmatrix}
h(\mathbf k) & \Delta(\mathbf k) \\
\Delta^\dagger(\mathbf k) & h^{\mathsf T}(-\mathbf k)
\end{pmatrix},
\end{aligned}
\label{eq:HBdG}
\end{equation}
with $\Psi_{\mathbf k} = \begin{pmatrix} a_{\mathbf k}, b_{\mathbf k}, c_{\mathbf k}, d_{\mathbf k}, a^\dagger_{-\mathbf k}, b^\dagger_{-\mathbf k}, c^\dagger_{-\mathbf k}, d^\dagger_{-\mathbf k}\end{pmatrix}^{\mathsf T}$; the magnon operators $a_{\mathbf k}$, $b_{\mathbf k}$, $c_{\mathbf k}$, and $d_{\mathbf k}$ are defined in the Methods section.
The diagonal hopping block, which couples parallel spin pairs ($A$--$D$ and $B$--$C$), is given by
\begin{equation}
h(\mathbf k) = \begin{pmatrix}
h_0 & 0 & 0 & h_{AD}(\mathbf k) \\
0 & h_0 & h_{BC}(\mathbf k) & 0 \\
0 & h_{BC}^*(\mathbf k) & h_0 & 0 \\
h_{AD}^*(\mathbf k) & 0 & 0 & h_0
\end{pmatrix},
\label{eq:hblock}
\end{equation}
where the matrix elements $h_0$, $h_{AD}(\mathbf k)$, and $h_{BC}(\mathbf k)$ are given by
\begin{equation}
\begin{aligned}
h_0 = &\; S\big[2J_1(1+\alpha) + J_2(1+\alpha+2\beta) + 2K_z\big], \\
h_{AD}(\mathbf k) = &\; -J_2 S\big[\alpha + e^{-i(k_x+k_y)} + \beta\big(e^{-ik_x} + e^{-ik_y}\big)\big], \\
h_{BC}(\mathbf k) = &\; -J_2 S\big[\alpha + e^{i(k_x-k_y)} + \beta\big(e^{-ik_y} + e^{ik_x}\big)\big].
\end{aligned}
\label{eq:hmatrixelements}
\end{equation}
The off-diagonal pairing block, which couples only the antiparallel spin pairs ($A$--$B$, $A$--$C$, $D$--$B$, and $D$--$C$), is given by
\begin{equation}\label{eq:deltablock}
\begin{aligned}
\Delta(\mathbf k) = \begin{pmatrix}
0 & \delta_x(\mathbf k) & \delta_y(\mathbf k) & 0 \\
\delta_x(-\mathbf k) & 0 & 0 & \delta_y(\mathbf k) \\
\delta_y(-\mathbf k) & 0 & 0 & \delta_x(\mathbf k) \\
0 & \delta_y(-\mathbf k) & \delta_x(-\mathbf k) & 0
\end{pmatrix}, 
\end{aligned}
\end{equation}
where 
\begin{equation}
\begin{aligned}
\delta_x(\mathbf k) = &\; J_1 S\big(\alpha + e^{-ik_x}\big), \\
\delta_y(\mathbf k) = &\; J_1 S\big(\alpha + e^{-ik_y}\big).
\end{aligned}
\end{equation}
Because the AFM bonds connect only antiparallel spins and the FM bonds only parallel ones, apart from their contributions to the onsite term $h_0$, $J_1$ enters only the pairing block and $J_2$ only the hopping block. This interaction selectivity underlies the chirality-sector decomposition below. We compute magnon band structures by numerically diagonalizing the bosonic dynamical matrix $D(\mathbf k) = \Sigma_3 \mathcal H_{\mathrm{BdG}}(\mathbf k)$ with $\Sigma_3 = \mathrm{diag}(1,1,1,1,-1,-1,-1,-1)$.

\subsection*{$d$-wave altermagnetic splitting}
\label{sec:sector-dwave}

\begin{figure}[tbp]
\centering
\includegraphics[width=\linewidth]{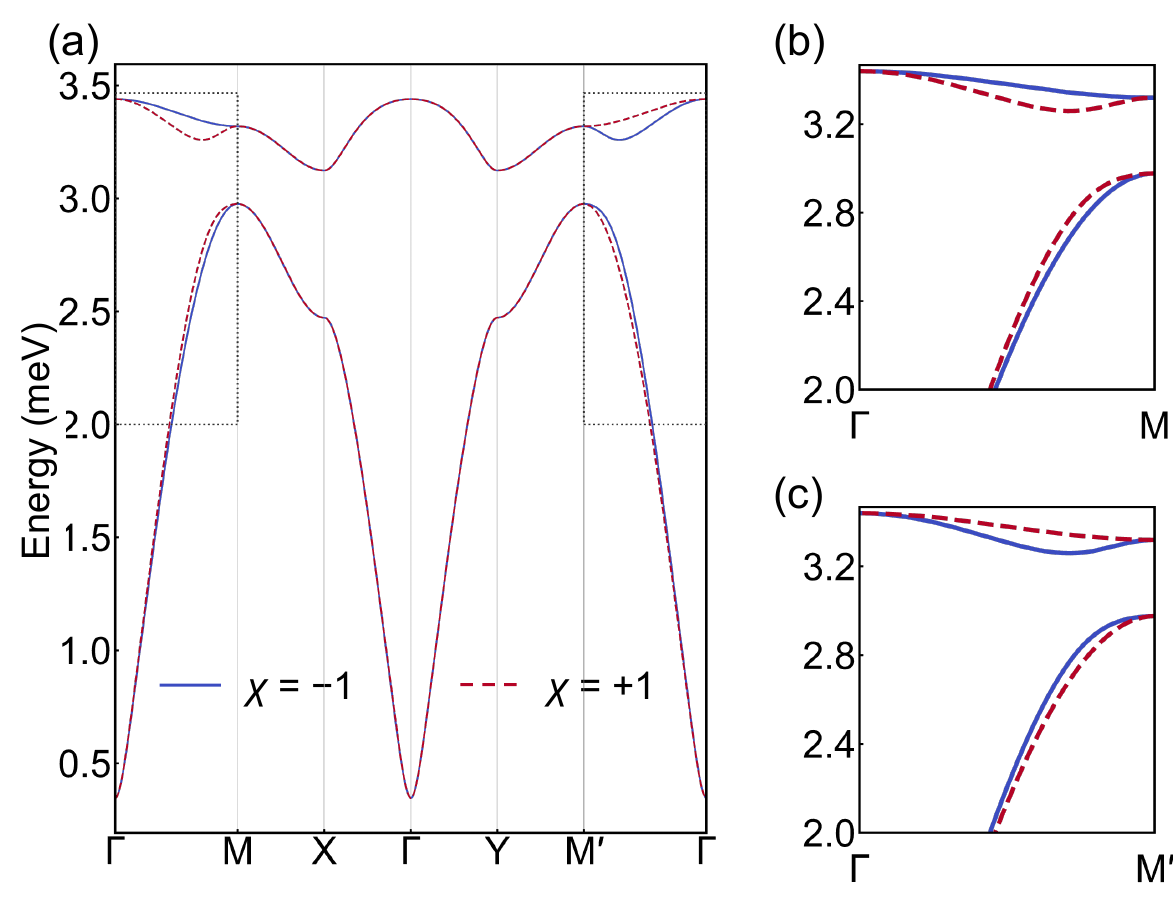}
\caption{
\textbf{Chirality-resolved magnon bands.}
(a) Bands along $\Gamma$--$M$--$X$--$\Gamma$--$Y$--$M'$--$\Gamma$ at $\alpha=0.5$ and $\beta=0.3$. Blue solid (red dashed) lines denote both bands of the $\chi=-1$ ($\chi=+1$) sector.
(b), (c) Enlarged bands along $\Gamma$--$M$ and $M'$--$\Gamma$, respectively, corresponding to the gray dotted boxes in (a).
Momenta are conjugate to unit-cell translations: $\Gamma=(0,0)$, $X=(\pi,0)$, $Y=(0,\pi)$, $M=(\pi,\pi)$, and $M'=(-\pi,\pi)$.
Other parameters are $J_1=1$~meV, $J_2=0.1$~meV, and $K_z=0.01$~meV.
}
\label{fig:sector}
\end{figure}

Figure~\ref{fig:sector}(a) shows the bands of this model at $\alpha = 0.5$ and $\beta = 0.3$. The magnon spectrum has four bands in total, and the lower and upper pairs each consist of two bands carrying opposite spin angular momenta. We identify the change in total spin angular momentum between the magnon vacuum $|\Omega\rangle$ and a one-magnon eigenstate $|1_n\rangle$ as the magnon chirality,
\begin{equation}
\chi_n\equiv\langle1_n|S^z_{\rm tot}|1_n\rangle-\langle\Omega|S^z_{\rm tot}|\Omega\rangle=\pm1.
\label{eq:chirality}
\end{equation}
The vacuum, the local HP states on each sublattice, and the one-magnon eigenstates are defined in Supplementary Note 3.
 The chirality is conserved by $U(1)_{S^z}$, which is the spin-rotation symmetry about the $z$ axis that preserves the collinear order, so the bands can be labeled by their chirality.
 Bands of opposite chirality are degenerate along $\Gamma$--$X$ and $\Gamma$--$Y$ and split along $\Gamma$--$M$ and $\Gamma$--$M'$, with opposite signs on the two diagonals [Fig.~\ref{fig:sector}(b),(c)].
To separate the bands by chirality, we define the matrix collecting the sublattice chiralities,
\begin{align}
\chi_A = \chi_D = +1&, \qquad
\chi_B = \chi_C = -1, \nonumber\\
Q = \mathrm{diag}(\chi_A,\chi_B,\chi_C,\chi_D)&, \qquad
Q_{\mathrm{BdG}} =
\begin{pmatrix}
Q & 0 \\
0 & -Q
\end{pmatrix}.
\label{eq:Q}
\end{align}
The minus sign on the lower-right block of $Q_{\mathrm{BdG}}$, the hole block, reflects that annihilating a magnon of chirality $-\chi$ changes $S^z$ by the same amount as creating one of chirality $+\chi$. This matrix commutes with the dynamical matrix,
$[D(\mathbf k), Q_{\mathrm{BdG}}] = 0$ (Methods). The projectors $P_\pm = \tfrac12(1 \pm Q_{\mathrm{BdG}})$ therefore split the dynamical matrix into two chirality-sector blocks:
\begin{align}
D(\mathbf k) &= P_+D(\mathbf k)P_+ + P_-D(\mathbf k)P_-
\nonumber\\&= D_+(\mathbf k) + D_-(\mathbf k).
\label{eq:blockdiag}
\end{align}
Every magnon mode of $D_\pm(\mathbf k)$ carries the chirality $\chi_n=\pm1$ of Eq.~\eqref{eq:chirality} (Supplementary Note 3).

\begin{figure}[tbp]
\centering
\includegraphics[width=\linewidth]{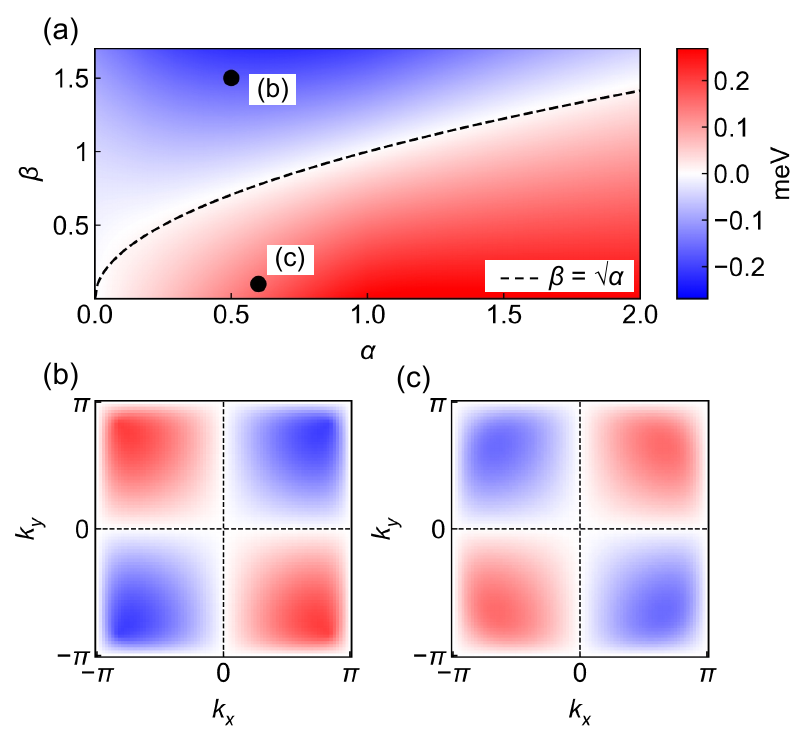}
\caption{\textbf{Evolution of magnon band splitting with $\alpha$ and $\beta$.}
(a) Amplitude obtained by fitting $\Delta E_L(\mathbf{k})$ in Eq.~\eqref{eq:deltaE} to $\sin k_x\sin k_y$ over the BZ, plotted on the $(\alpha,\beta)$ plane. Circles mark the parameters of (b) and (c).
The dashed black line shows $\beta=\sqrt{\alpha}$. Values at $\alpha<0.1$ or $\beta<0.05$ are linearly extrapolated for display.
(b) $\Delta E_L(\mathbf{k})$ over the BZ at $(\alpha,\beta) = (0.5, 1.5)$.
(c) Same as (b) at $(0.6, 0.1)$.
All panels share the color bar beside (a), which gives the fitted amplitude in (a) and $\Delta E_L$ in (b), (c), in meV, on a scale symmetric about zero.
The remaining parameters are $J_1 = 1$~meV, $J_2 = 0.1$~meV, and $K_z = 0.01$~meV.}
\label{fig:dwave}
\end{figure}

To verify that the system retains the $d$-wave magnon band splitting under dimerization, 
we introduce the energy difference 
\begin{align}
\Delta E_L(\mathbf k) = E_L^{+}(\mathbf k) - E_L^{-}(\mathbf k),
\label{eq:deltaE}
\end{align}
as a quantitative measure, where $E_L^{+}(\mathbf k)$ and $E_L^{-}(\mathbf k)$ denote the energies of the lower bands of $D_{\pm}(\mathbf k)$, respectively. The corresponding upper-band energies are denoted by $E_U^{\pm}(\mathbf k)$.
Figure~\ref{fig:dwave}(b) maps $\Delta E_L$ over the entire Brillouin zone (BZ) at $(\alpha,\beta)=(0.5,1.5)$. The nodal lines lie along $k_x = 0,\pi$ and $k_y = 0,\pi$, and the sign alternates every $90\degree$ --- the $d_{xy}$ form. To track how the splitting varies across the parameter space, we fit $\Delta E_L(\mathbf k)$ to $\sin k_x \sin k_y$, the simplest lattice harmonic compatible with the observed nodal structure, and summarize it by a single amplitude. Figure~\ref{fig:dwave}(a) maps this amplitude on the $(\alpha, \beta)$ plane, with the parameters of Fig.~\ref{fig:dwave}(b) marked as a point on one side of the zero contour. The amplitude varies smoothly over the plane and vanishes only on this single contour, with opposite signs on its two sides and a magnitude that grows away from it. At the parameter point shown in Fig.~\ref{fig:dwave}(c), on the opposite side of the zero contour, the splitting has the opposite sign pattern to that in Fig.~\ref{fig:dwave}(b), while the nodal lines and the $d_{xy}$ form are unchanged. The amplitude thus tracks how the sign and magnitude of the splitting change with $\alpha$ and $\beta$, whereas the nodal lines themselves are fixed by symmetry, as shown below.

The origin of this splitting is the parallel-spin interactions. The $J_2$ family, which mediates the parallel-spin bonds, gives the hopping elements $h_{AD}$ and $h_{BC}$, and at $J_2=0$ the two sectors are degenerate at every momentum. Where the splitting may appear is set by symmetry. Away from the antiferromagnetic point $\alpha=\beta=1$, no translation or inversion maps the $(A,D)$ pair onto the $(B,C)$ pair, and the two pairs are related only by rotations and mirrors, which is the defining condition of an altermagnet \cite{smejkal2022a,smejkal2022b}. The symmetries of the system that connect the two pairs are the spin-group elements $[C_2\|C_{4z}]$ and $[C_2\|M_{x(y)}]$ --- a spin flip combined with a fourfold rotation about the $z$ axis or with a mirror about the $x$ ($y$) axis --- and these elements exchange the two chirality sectors themselves. The two sectors are therefore exact mirror images of each other, and $\Delta E$ carries odd parity under this mirror:
\begin{align}
\Delta E_{L,U}(-k_x, k_y) &= -\Delta E_{L,U}(k_x, k_y), \nonumber\\
\Delta E_{L,U}(k_x, -k_y) &= -\Delta E_{L,U}(k_x, k_y).
\label{eq:mirrorodd}
\end{align}
This odd parity enforces the nodal lines at $k_x = 0,\pi$ and $k_y = 0,\pi$. Neglecting the pairing term, the size and sign of the splitting are controlled by the imbalance between the two hopping amplitudes:

\begin{align}
|h_{AD}(\mathbf k)|^2 - |h_{BC}(\mathbf k)|^2
 = -4J_2^2S^2\,(\alpha-\beta^2)\,\sin k_x \sin k_y .
\label{eq:dwave}
\end{align}
At finite $J_1$, the pairing term also contributes to the energy splitting and shifts its zero contour away from $\beta=\sqrt{\alpha}$, the condition obtained when the pairing term is neglected [dashed black line in Fig.~\ref{fig:dwave}(a)].
By contrast, since variations of $\alpha$ and $\beta$ preserve the $[C_2\|M]$ symmetry, the nodal lines remain fixed over the entire parameter space. The nodal structure of the splitting is therefore not accidental but enforced by symmetry, whereas its overall sign and magnitude depend on $\alpha$ and $\beta$.

\subsection*{Sector obstructed atomic limits and in-gap edge modes}
\label{sec:oal}

\begin{figure}[tbp]
\centering
\includegraphics[width=\linewidth]{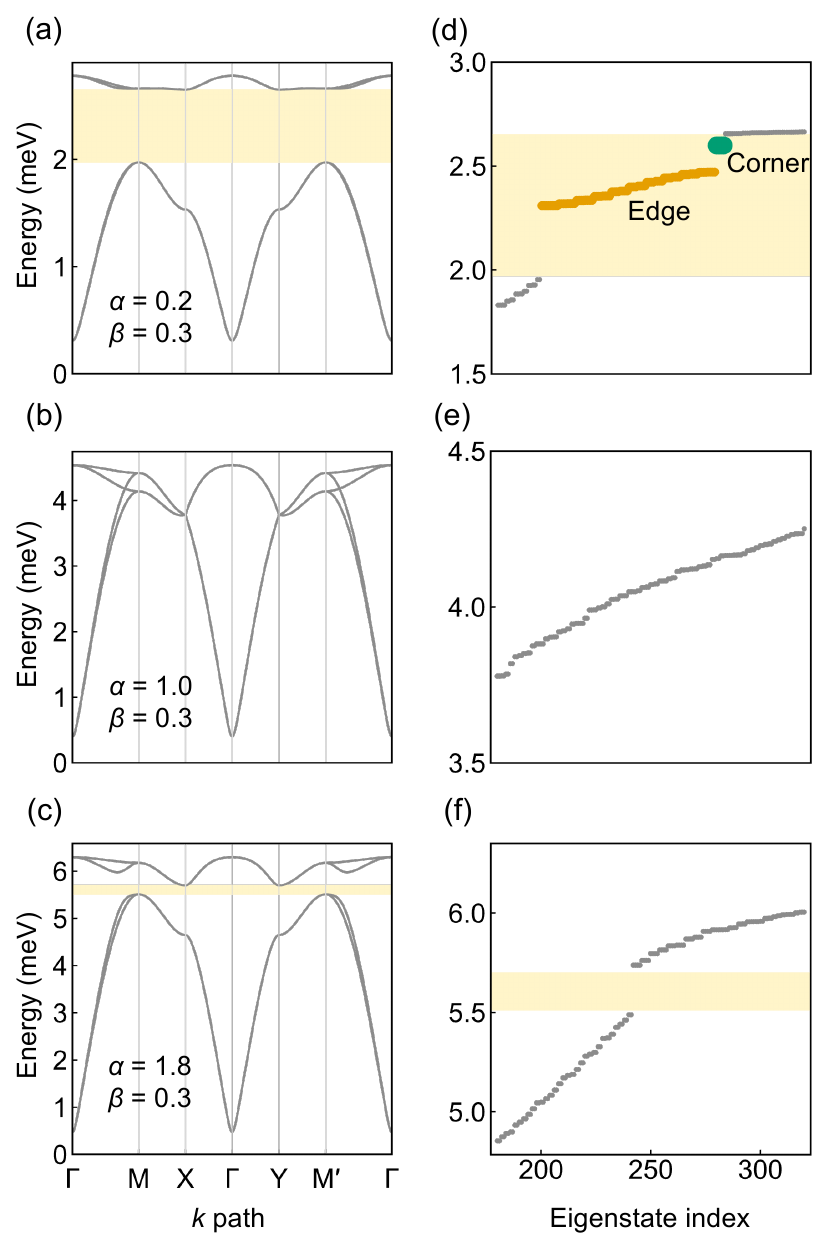}
\caption{\textbf{Bulk bands and finite-sample spectra along the dimerization sweep.}
(a)--(c) Bulk magnon bands at $\beta=0.3$ for (a) $\alpha=0.2$, (b) $\alpha=1.0$, and (c) $\alpha=1.8$, corresponding to A, B, and C in Fig.~\ref{fig:oal}(b).
(d)--(f) Energy spectra of $11\times11$-cell square samples at the same parameters, with unit-cell-preserving termination and bulk-valued boundary onsite terms.
Pale-yellow shading marks the full bulk gap when present. In (d), orange points denote edge-localized modes and green points denote four nearly degenerate corner-localized modes.
Gray points denote the remaining eigenstates in the displayed index window; the marker areas of edge and corner modes grow with their edge and corner weights.
The remaining parameters are $S=1$, $J_1=1$~meV, $J_2=0.1$~meV, and $K_z=0.01$~meV.}
\label{fig:repr}
\end{figure}

We examine the SSH transition and the evolution of the boundary modes by varying the dimerization parameter $\alpha$. Figure~\ref{fig:repr} shows the bulk bands and the finite-system spectra at several values of $\alpha$ for $\beta=0.3$. The left column shows the bulk bands, and the right column the spectra of finite square samples at the same parameters. At small $\alpha<0.62$, the four bands form two pairs separated by a full bulk gap, an energy interval containing no bulk states at any momentum [Fig.~\ref{fig:repr}(a)]. In the finite sample, boundary modes appear within this gap, separated from the bulk modes [Fig.~\ref{fig:repr}(d)]. For intermediate values $0.62\leq\alpha<1.56$, however, the full gap closes and the lower and upper bulk bands overlap in energy, although, except at $\alpha=1$, the two bands within each sector remain separated at every momentum. The boundary modes then lie in the same energy interval as the bulk bands. At the special point $\alpha=1$, where the dimerization vanishes, the lower and upper bands of each chirality sector ($\chi=\pm1$) touch at the $X$ and $Y$ points and on the diagonal paths [Fig.~\ref{fig:repr}(b)]. For $\alpha>1.56$, the bands within each chirality sector separate again at every momentum and the full gap is restored [Fig.~\ref{fig:repr}(c)]. In contrast to the small-$\alpha$ case, no in-gap modes are found in the finite sample [Fig.~\ref{fig:repr}(f)].

\begin{figure}[tbp]
\centering
\includegraphics[width=0.9\linewidth]{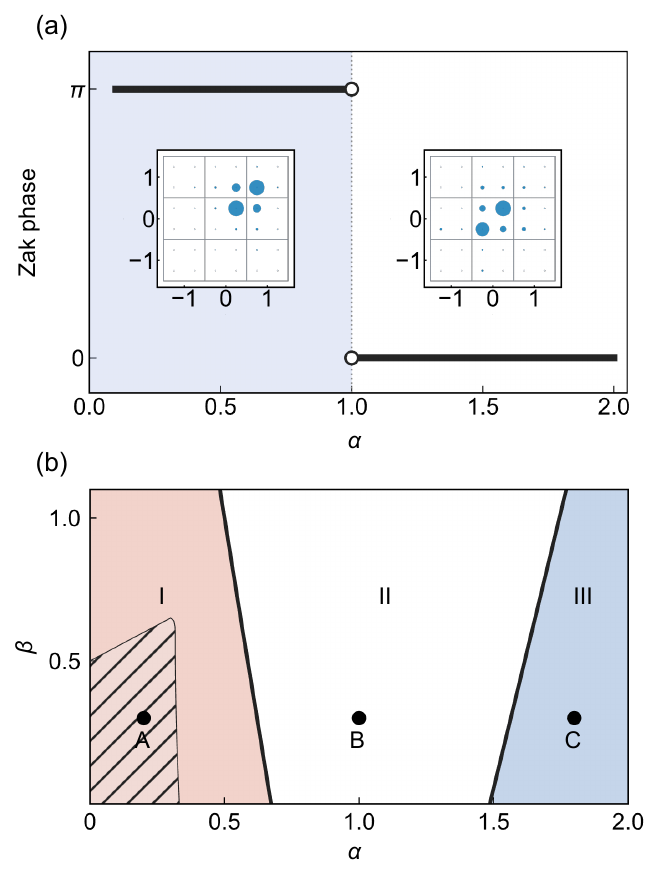}
\caption{\textbf{Sector Zak phases and the full-gap phase diagram.}
(a) Directional Zak phases of the lower sector band at $\beta=0.3$. They coincide for both chirality sectors and both directions and are shown as a single line; open circles mark $\alpha=1$, where the lower and upper sector bands touch and the Zak phase is undefined.
Insets show the site-resolved weight $|u|^2+|v|^2$ of the $\chi=+1$ Wannier function at $\alpha=0.2$ (left) and $\alpha=1.8$ (right); marker areas are proportional to the weight, and gray lines mark unit-cell boundaries. Coordinates are relative to the cell center in lattice-period units.
(b) Full-gap phase diagram: I, topological altermagnon (gapped OAL); II, no full gap; III, gapped trivial. Black lines mark the analytic full-gap boundaries. A--C correspond to the rows of Fig.~\ref{fig:repr} at $\beta=0.3$.
Hatching marks the region in which square samples host in-gap corner modes.
Other parameters are as in Fig.~\ref{fig:repr}.}
\label{fig:oal}
\end{figure}

The spectral changes at $\alpha=1$ described above can be interpreted as signatures of an SSH topological transition. To characterize this transition with the associated bulk invariant, we calculate the Zak phase of the lower band separately for each chirality sector and each momentum direction~\cite{liu2017zeroberry},
\begin{equation}
\gamma_i^{(s)} = i\oint dk_i\,
\langle u_{\mathbf k}^{(s)}|\Sigma_3|\partial_{k_i}u_{\mathbf k}^{(s)}\rangle,
\qquad i=x,y,\quad s=\pm.
\label{eq:zak}
\end{equation}
Here, $u_{\mathbf k}^{(s)}$ is the eigenvector of the lower band of the sector dynamical matrix $D_s(\mathbf k)$. When the band is isolated, the directional Zak phase is quantized and independent of the momentum component perpendicular to the integration direction (Methods). Figure~\ref{fig:oal}(a) shows the sector Zak phases as a function of $\alpha$ at $\beta=0.3$. In both sectors and both directions, the Zak phases are $\pi$ for $\alpha<1$ and $0$ for $\alpha>1$. The change in the Zak phases coincides with the touching of the lower and upper bands within each sector at $\alpha=1$. Since the two sectors give the same values, we use $\gamma_i\equiv\gamma_i^{(+)}=\gamma_i^{(-)}$. 

The insets in Fig.~\ref{fig:oal}(a) show the site-resolved weights of Wannier functions in the $\alpha<1$ and $\alpha>1$ regimes, using the same reference unit cell. The corresponding sector Wannier centers follow from the Zak phases: taking the cell center as the origin, the Wannier center lies at $(0,0)$ when both directional Zak phases are 0, and at the cell corner $(1/2,1/2)$ when both are $\pi$. Relative to an atomic-limit reference with the center inside the unit cell, this displacement characterizes each sector at $\alpha<1$ as an OAL~\cite{bradlyn2017}.
Here, the sector Wannier center is given, in units of the lattice period, by $r_i^{(s)}=\gamma_i^{(s)}/(2\pi)\pmod 1$~\cite{zak1989,kingsmith1993}. As long as the sector decomposition and band isolation are maintained, the Zak phase varies continuously modulo $2\pi$ under continuous deformations of the band structure. If the symmetry quantizing the Zak phase to $0$ or $\pi$ is also preserved, such continuous deformations cannot change its quantized value. Consequently, a sector with Wannier center at $(1/2,1/2)$ cannot be deformed into one centered at $(0,0)$ without closing the sector
gap or breaking the quantizing symmetry~\cite{bradlyn2017}, and the OAL character relative to the chosen reference is preserved.

Taking together the gap-opening pattern and the bulk topological invariant established in the preceding two paragraphs, we construct a global phase diagram in the $(\alpha,\beta)$ plane [Fig.~\ref{fig:oal}(b)]. In Region I, a full gap is present and all directional sector
Zak phases are $\pi$. The bulk gap and the nontrivial Zak phases characterize this region as a gapped OAL, which we call the topological altermagnon phase.
In Region II, the Zak phases still mark $\alpha<1$ as topologically nontrivial where the sector bands remain isolated, but without a full gap the edge modes are no longer spectrally isolated from the bulk bands, and any perturbation that hybridizes them with bulk states at the same energy can remove them.
In Region III, the full gap reopens and the Zak phases become trivial. The two black solid lines marking the full-gap boundaries between the three phases are obtained from the gap-closing condition at the high-symmetry points (derived in Methods). The magnon band structures at three representative parameter sets, labeled A, B, and C, one in each phase, are plotted in Figs.~\ref{fig:repr}(a)--(c).

\begin{figure}[tbp]
\centering
\includegraphics[width=\linewidth]{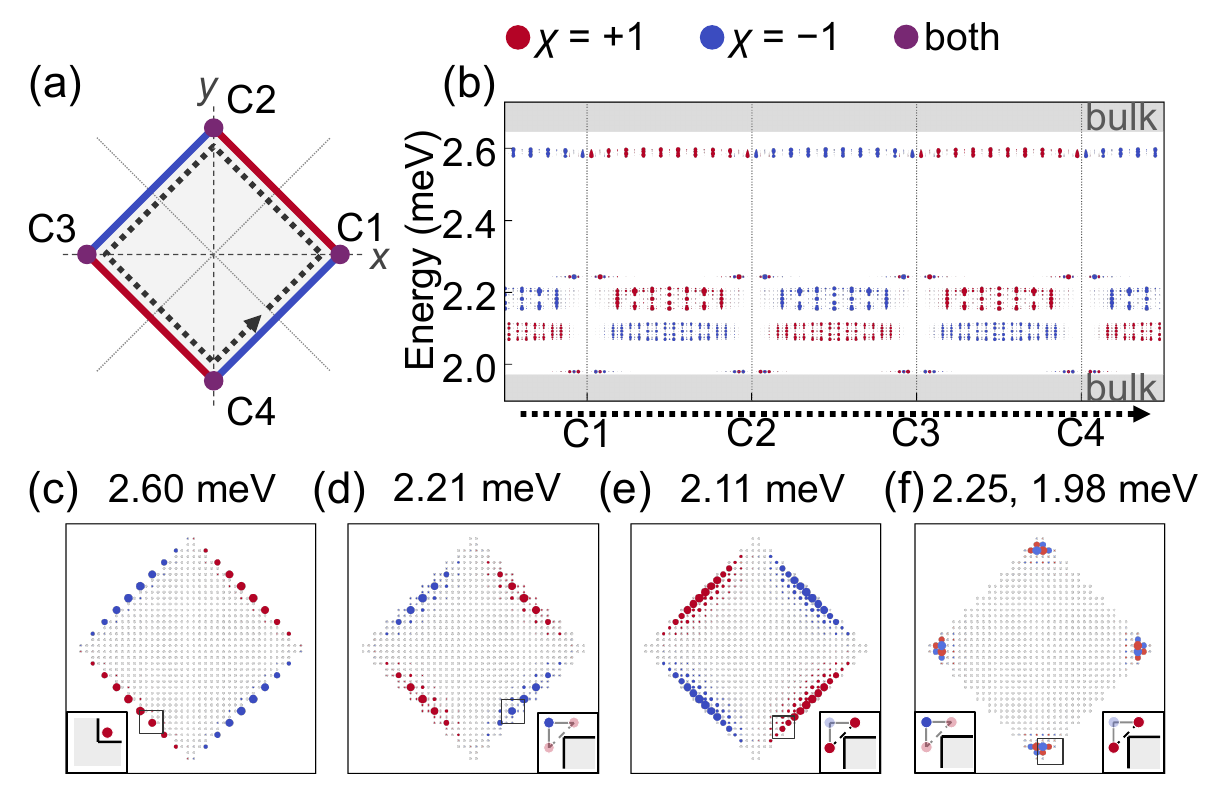}
\caption{\textbf{Chirality-selective edges and chirality-degenerate corners of a diamond-shaped sample.}
(a) Schematic of the chirality selectivity of the in-gap boundary modes. The dotted arrow indicates the horizontal axis of (b). (b) Energies of the in-gap modes, with each point of their real-space distributions placed at the nearest position on the dotted arrow in (a). The bulk regions are shaded gray.
(c)--(e) Real-space intensity summed over four nearly degenerate modes of the highest, middle, and lowest edge branches in (b), respectively, with their energies.
(f) Intensity summed over all corner modes in (b).
Blue and red denote the $\chi=-1$ and $\chi=+1$ modes, respectively, and purple in (a) marks where the two are hardly separated. In (b)--(f), the marker area is proportional to the intensity. The insets in (c)--(f) show the intercell bonds in the boxed regions, with the left and right insets in (f) for the higher- and lower-energy corner modes.
The sample consists of the cells with $|n_x|+|n_y|\le9$, where $(n_x,n_y)$ are integer cell coordinates from the central cell. The parameters are $(\alpha,\beta)=(0.2,0.3)$ at point A in Fig.~\ref{fig:oal}(b), $S=1$, $J_1=1$~meV, $J_2=0.1$~meV, and $K_z=0.01$~meV.}
\label{fig:oal_dia}
\end{figure}

\begin{figure}[tbp]
\centering
\includegraphics[width=\linewidth]{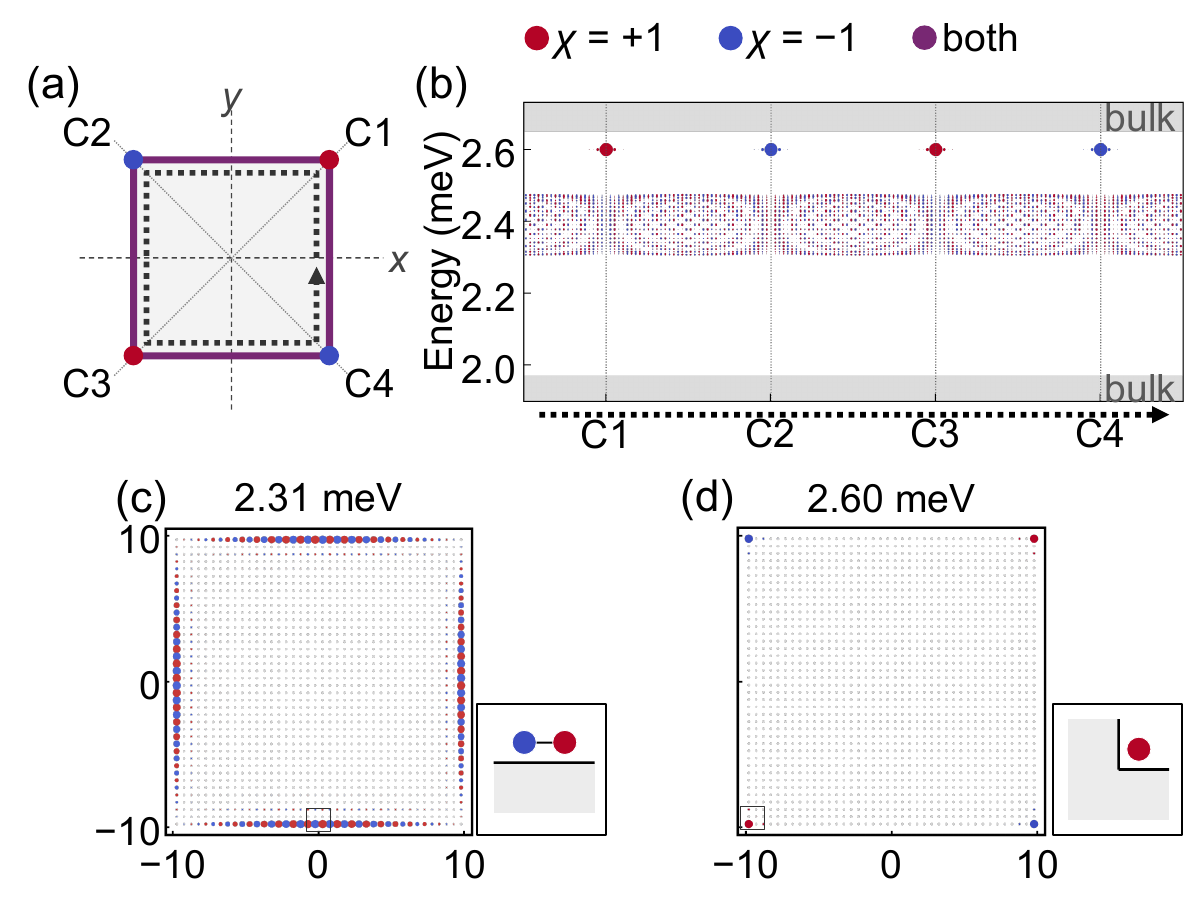}
\caption{\textbf{Chirality-degenerate edges and chirality-selective corners of a square sample.}
(a) Schematic of the chirality selectivity of the in-gap boundary modes in the square sample. It summarizes the real-space distributions of the in-gap edge and corner modes.
(b) Position-resolved in-gap states of the square sample, drawn as in Fig.~\ref{fig:oal_dia}(b). One edge branch and corner modes at one energy appear, localized along the dotted arrow in (a).
(c) Real-space intensity summed over the eight modes at the lowest energy of the edge branch in (b).
(d) Intensity summed over the four corner modes.
The insets in (c) and (d) are schematics of the intercell bonds in the boxed regions.
The sample is $20\times20$ cells, and the parameters and other plotting conventions are as in Fig.~\ref{fig:oal_dia}.}
\label{fig:oal_square}
\end{figure}

The in-gap boundary modes seen at point A [Fig.~\ref{fig:repr}(d)] are the boundary manifestation of the sector OAL in Region I.
At a boundary cut between unit cells, only some of the sites at the cell corners where the Wannier centers lie remain and form fragments, and these fragments produce the in-gap modes. Indeed, for the termination used here, in-gap edge modes appear at every sampled point in Region I and at none of the trivial points examined in Region III [Fig.~\ref{fig:repr}(f); and Supplementary Fig.~S1], whereas the corner modes of square samples appear within the estimated window hatched in Fig.~\ref{fig:oal}(b).
This supports the conclusion that the in-gap modes do not arise accidentally at specific parameters but originate from the sector OAL.

\subsection*{Chirality selectivity of the boundary modes}

We call an edge or a corner chirality-selective (hereafter, selective) when the in-gap modes localized on it all carry a single chirality at each energy, so that a mode of either chirality can be addressed by choosing the position and the energy. Figures~\ref{fig:oal_dia}(a) and \ref{fig:oal_square}(a) are schematics summarizing the boundary modes in the samples of the two geometries, in which the parts marked in red and blue are selective and the parts marked in purple are not. Fig.~\ref{fig:oal_dia}(b) and Fig.~\ref{fig:oal_square}(b) show this in more detail and display the energies of the boundary modes against the distance measured along the sample perimeter. These panels show both the edge-mode branches extending along the perimeter and the corner modes localized only at the corners, and comparing them with Fig.~\ref{fig:oal_dia}(a) and Fig.~\ref{fig:oal_square}(a) makes the selectivity clear. In the selective parts, the intervals occupied by the red and blue points are clearly separated, whereas in the non-selective parts the points of the two colors are mixed and cannot be distinguished. Selectivity is forbidden on an edge or a corner made of symmetry-related opposite-spin pairs, by which we mean pairs of opposite-spin sites exchanged by a symmetry operation that combines spin reversal with a mirror about a line parallel to the $x$ or $y$ axis and maps that edge or corner onto itself; this operation is a symmetry of the whole finite sample or, in the dimerized limit below, of the isolated fragment. Such an operation reverses the chirality, so it maps every boundary mode of one chirality localized there onto a mode of the other chirality at the same energy. Which sublattices the boundary modes occupy becomes explicit in the dimerized limit $\alpha,\beta\to0$. In this limit the intracell and cross couplings vanish, and the lattice breaks up into isolated four-site clusters, one at each cell corner, whose sites are coupled only by the intercell exchange. A boundary cuts some of these clusters into incomplete fragments, and the boundary modes are combinations of the fragment eigenstates, so their sublattice content can be read off directly. We use this limit to interpret the boundary modes of the two geometries in turn. For convenience, the corners are labeled C1--C4 counterclockwise along the boundary.

In the diamond-shaped sample, all edges are selective [Figs.~\ref{fig:oal_dia}(a) and (b)]. This can be confirmed by comparing Figs.~\ref{fig:oal_dia}(c)--(e), in which the intensities of four nearly degenerate modes from each of the three edge branches in Fig.~\ref{fig:oal_dia}(b) are summed, with Fig.~\ref{fig:oal_dia}(f), in which those of all corner modes are summed. The three edge branches have different sublattice compositions [insets of Figs.~\ref{fig:oal_dia}(c)--(e)]. The highest branch is formed by the outermost one-site fragments, which are isolated in this limit, and carries the chirality of their sublattice: $\chi=+1$ on the C1--C2 and C3--C4 edges (sublattices $D$ and $A$, respectively) and $\chi=-1$ on the other two ($C$ and $B$). The other two branches are formed by three-site fragments, each consisting of a same-spin pair joined by $J_2$ and a lone opposite-spin site with no $J_2$ partner within the fragment. The $J_2$ bond splits the two in-gap modes of such a fragment, which have opposite chiralities, by exactly $J_2$; the middle branch carries the chirality of the lone site and the lower branch that of the pair. Because the pair is $(B,C)$ on the C1--C2 and C3--C4 edges and $(A,D)$ on the other two, adjacent edges carry opposite chiralities in every branch. None of these fragments contains a symmetry-related opposite-spin pair, so selectivity is allowed on every edge, and the $J_2$ splitting separates the two chiralities in energy on a given edge. Since the middle and lower branches are separated by a small gap [Fig.~\ref{fig:oal_dia}(b)], a single chirality could in principle be excited at a given edge by a local terahertz field tuned to the corresponding frequency.

The situation is different at the corners. A corner mode of the diamond-shaped sample combines two three-site fragments, one at the end of each of the two adjacent edges, which are coupled by the intracell and cross couplings near the vertex. Spin reversal combined with the mirror about the axis through the vertex maps one fragment onto the other, so their corresponding sites form symmetry-related opposite-spin pairs, and selectivity is forbidden at the corners [Fig.~\ref{fig:oal_dia}(f)]. The fragment picture also accounts for the number of in-gap modes away from the limit. Counting the fragments gives, per chirality, $6(N-2)$ edge modes and 8 corner modes for a diamond-shaped sample with $N$ cells along each edge, 56 in total for the sample of Fig.~\ref{fig:oal_dia} ($N=10$), which equals the number of in-gap modes per chirality at point A [Fig.~\ref{fig:oal_dia}(b)].

In the square sample, by contrast, selectivity is forbidden on all edges [Figs.~\ref{fig:oal_square}(a) and (b)]: in the single edge branch of Fig.~\ref{fig:oal_square}(b), the two chiralities overlap in energy on every edge. The inset of Fig.~\ref{fig:oal_square}(c) shows the reason: in the limit, the edges consist of two-site fragments, each a symmetry-related opposite-spin pair, which give modes of the two chiralities at the same energy. Selectivity instead appears at the corners [Fig.~\ref{fig:oal_square}(d)]. Each corner fragment is a single outermost site [inset of Fig.~\ref{fig:oal_square}(d)], which in the dimerized limit gives a mode at $h_0$ with the chirality of its sublattice: $\chi=+1$ at C1 ($D$) and C3 ($A$), and $\chi=-1$ at C2 ($C$) and C4 ($B$). Counting the fragments in the same way gives $4(N-1)$ edge modes and 2 corner modes per chirality, 78 for the $20\times20$ sample, again equal to the number of in-gap modes per chirality at point A [Fig.~\ref{fig:oal_square}(b)].

The two geometries thus obey a single rule, which follows from the spin-group symmetry that fixes the nodal lines of the bulk splitting. Both samples are invariant under $[C_2\|M_x]$ and $[C_2\|M_y]$, which combine spin reversal with the mirror about the $x$ and $y$ axes, respectively, and therefore reverse the chirality. If one of these operations maps an edge or a corner onto itself, it maps every $\chi=+1$ boundary mode localized there onto a $\chi=-1$ mode at the same energy, and that edge or corner cannot be selective. This is the case for each edge of the square sample, which is mapped onto itself by one of the two operations, and for each corner of the diamond-shaped sample, which lies on the $x$ or $y$ axis. By contrast, these operations map each edge of the diamond-shaped sample onto an adjacent edge, and each corner of the square sample onto an adjacent corner. The only nonidentity point-group operation that maps such an edge or corner onto itself is the diagonal mirror through it, which preserves the chirality, so its boundary modes can have a single chirality at each energy; when they do, the modes on adjacent edges or corners have opposite chiralities. In momentum space, the same two operations fix the lines $k_y=0,\pi$ and $k_x=0,\pi$, respectively, which are the nodal lines of the bulk splitting [Eq.~\eqref{eq:mirrorodd}]. The chirality degeneracy of the bulk bands and that of the boundary modes thus have the same origin.

Both the dimerization and the parallel-spin $J_2$ bonds are needed for this selectivity at point A. Without the dimerization there is no full gap and hence no in-gap boundary mode, and without the parallel-spin $J_2$ bonds the chirality polarization of each edge branch of the diamond-shaped sample is reduced in magnitude from above 0.98 to 0.03, while the corner level of the square sample reaches the top of the upper bulk band (Methods). This suggests the dimerized altermagnetic magnon lattice as a simple platform for chirality-selective topological magnons.

In summary, the topology of the dimerized magnon bands is captured by Zak phases resolved by chirality sector and momentum direction. This characterization requires the lower band in each chirality sector to be isolated throughout the BZ. Where the sector Zak phases are nontrivial and a full bulk gap is also open, the system realizes the gapped OAL regime induced by the SSH dimerization. Throughout the sampled gapped OAL regime, in-gap edge modes appear spectrally separated from the bulk at the terminations considered, and the corner modes of the square sample appear in part of that regime [hatched region in Fig.~\ref{fig:oal}(b)]. The chirality of the boundary modes depends on the orientation of the edge or corner: on the diagonal edges of the diamond-shaped sample and at the corners of the square sample, the modes found here carry a single chirality at each energy, reflecting the altermagnetic symmetry. The gapped OAL, which hosts these boundary modes, defines the topological altermagnon phase.

\subsection*{Other topological invariants}

Full-band diagnostics used in studies of two-dimensional band topology include the second Stiefel--Whitney class~\cite{ahn2018,ahn2019sw} and the nested Wilson loop~\cite{benalcazar2017science,benalcazar2017prb}; see Ref.~\cite{xie2021} for a review of higher-order band topology. Here, we briefly discuss why these two diagnostics do not characterize the topological structure of our system; the derivation and a numerical check of $w_2$ are given in Supplementary Note 1.

The second Stiefel--Whitney number $w_2$ is the degree-two characteristic class of the
real bundle formed by the two lower bands, evaluated on the BZ torus as a $\mathbb Z_2$
number \cite{ahn2018,ahn2019sw}, defined when this two-band bundle is separated from the remaining bands. Since the dynamical matrix separates as
$D = D_+ \oplus D_-$, this bundle is the direct sum of two sector line bundles, whose
first characteristic classes are equivalent to the directional sector Zak phases. The
Whitney sum formula then reduces $w_2$ to a sum of cross products of the two sector Zak
phases (Supplementary Note 1):
\begin{equation}
w_2 = \frac{\gamma_x^{(+)}\gamma_y^{(-)} + \gamma_y^{(+)}\gamma_x^{(-)}}{\pi^{2}}
\ \mathrm{mod}\ 2.
\label{eq:w2sector}
\end{equation}
Because the sector-exchange $[C_2\|M]$ symmetry forces the two sector Zak phases to be equal [Fig.~\ref{fig:oal}(a)], the right-hand side of Eq.~\eqref{eq:w2sector} equals $2(\gamma_x^{(+)}/\pi)(\gamma_y^{(+)}/\pi)$, which is even. The second Stiefel--Whitney number therefore vanishes wherever the lower two-band bundle is isolated.

The nested Wilson loop is defined on a Wannier sector --- a group of Wannier bands
separated from the rest of the Wannier spectrum by a Wannier gap
\cite{benalcazar2017science,benalcazar2017prb}. Concretely, one computes the Wannier bands
of the two lower bands along $k_{x(y)}$ and, when the gap is well defined, evaluates a
Wilson loop along $k_{y(x)}$ on the states $|w_j(\mathbf k)\rangle$ of one sector:
\begin{align}
\tilde W_y(k_x) &= \mathcal P \exp\!\Big[\, i\!\oint\! dk_y\, \tilde{\mathcal A}_y(\mathbf k)\Big],
\nonumber\\
\big[\tilde{\mathcal A}_y(\mathbf k)\big]_{jj'} &= i\,\big\langle w_j(\mathbf k) \big|\,
\Sigma_3\, \partial_{k_y} w_{j'}(\mathbf k) \big\rangle.
\label{eq:nestedW}
\end{align}
The phase of its determinant, divided by $2\pi$ and averaged over the transverse momentum, gives the secondary polarization $p_y$, whose quantization requires the appropriate symmetry. The standard construction, based on spectrally separated Wannier sectors, therefore requires a gapped Wannier spectrum. In our system, the block structure of the dynamical matrix yields
$W(k_y) = W_+(k_y) \oplus W_-(k_y)$, where $W(k_y)$ is the Wilson loop of the two lower bands along $k_x$ at fixed $k_y$, whose eigenphases divided by $2\pi$ give the Wannier spectrum, and $W_\pm(k_y)$ are its sector components. In this case the two Wilson-loop eigenphases are precisely the two $k_y$-resolved chirality-sector Zak phases; the Wannier centers are these phases divided by $2\pi$, modulo one. Each sector is a real line bundle, so its
loop phase is quantized at every point and hence flat, and the $[C_2\|M]$ symmetry forces
the values of the two sectors to be equal. The two Wannier bands are therefore degenerate
at every point, and no gapped Wannier spectrum exists. With this prerequisite unmet, the standard nested Wilson-loop construction based on spectrally separated Wannier sectors is not applicable.
 Hence the second Stiefel--Whitney number vanishes and the standard nested Wilson-loop construction is unavailable in this system. The full Wilson spectrum nevertheless retains the sector eigenphases, whereas a sector-level diagnostic such as the chirality-resolved Zak phase makes their chirality and OAL character explicit.

\section*{Discussion}
\label{sec:discussion}

We have shown that the magnons of this model are $d$-wave altermagnetic --- the nodal lines are protected by the spin-group mirrors as $\alpha$ and $\beta$ vary, while the size and sign of the splitting are controlled by the competition between the SSH dimerization and the cross-coupling, including the finite-$J_1$ pairing contribution. 
We have also characterized the topology of this system by resolving the chirality --- each sector is an obstructed atomic limit characterized by its Zak phases for $\alpha<1$ where its bands are isolated, and in-gap edge modes are found throughout the sampled gapped OAL regime for the specified termination. On the diagonal edges of the diamond-shaped sample and at the corners of the square sample, the boundary modes are chirality-selective for the parameter values used in Figs.~\ref{fig:oal_dia} and \ref{fig:oal_square}, with opposite chirality on adjacent edges or corners at each energy, following the $d$-wave symmetry of the bulk splitting.

Orthogonally stacked bilayers of the van der Waals antiferromagnet CrPS$_4$, which have been predicted to host altermagnetic magnons~\cite{cui2026twisted}, are a candidate platform for our model. There the intralayer ferromagnetic exchange would play the role of the parallel-spin ($J_2$) bonds and the weak interlayer exchange that of the pairing ($J_1$) term, placing the bilayer in the regime $J_1\ll J_2$, unlike the parameters used here. Realizing the SSH transition would further require dimerizing these exchanges, potentially through strain, pressure, or superlattice design; a quantitative mapping to our Hamiltonian remains to be established.

On such platforms, local probes of the edge and corner modes, including their chirality, can be considered. Since the fingerprint of these in-gap modes is a local magnon density of states concentrated at the corresponding boundary locations, applying the inelastic tunneling spectroscopy based on scanning tunneling microscopy that observed magnon edge states in a monolayer magnet \cite{zhang2026magnonedge} to the edges and corners of a finite flake can test the positional selectivity of the in-gap peak, provided that the energy resolution separates it from the bulk continuum and nearby in-gap features. In addition, since a $z$-directed magnetic field pushes the energies of the two sectors in opposite directions, the direction in which an in-gap peak shifts with the field identifies its $\chi$. Under such a field, the corresponding peaks on adjacent edges of a diamond-shaped flake, or on adjacent corners of a square flake, move in opposite directions, which would reveal the spatial separation of chirality directly. The opposite chiralities of the split bulk altermagnetic magnons have been resolved directly by polarized inelastic neutron scattering~\cite{liu2026switchable}.

Our topological diagnosis of the dimerized system points to a caveat of broader relevance. 
A system in which an internal symmetry decomposes the bands into sectors can undergo a sector topological transition while selected invariants of the full band bundle remain trivial. Specifically, we showed that the second Stiefel--Whitney number vanishes, and the degenerate Wannier spectrum prevents the standard nested Wilson-loop construction. The full Wilson spectrum nevertheless retains the eigenphase information, and the sector Zak phases reveal its chirality-resolved OAL character. Terms that break the real structure may allow nonzero sector Chern numbers.

Finally, the chirality label itself is not restricted to this model. In any collinear magnet whose quadratic magnon theory preserves the axial $U(1)_{S^z}$, the Holstein--Primakoff channels are interaction-selective and the precession chirality $\chi = \Delta S^z$ is exactly conserved, so the chirality-sector decomposition is available and sector-resolved invariants can be defined for isolated band subspaces --- and, as here, they provide a natural tool for resolving the spin content of the band topology. Canted or noncollinear order (including canting induced by transverse DMI components) and transverse anisotropy, however, can destroy the label. A $z$-directed Zeeman field, by contrast, does not break the label; it only shifts the two sectors rigidly in opposite directions.
Furthermore, the SSH dimerization and sector-resolved OAL topology established here can motivate investigations of altermagnet-based superconductivity, whose BdG Hamiltonian shares a similar structure, to explore the possibility of corner- or edge-localized Bogoliubov quasiparticles~\cite{PhysRevB.108.184505, Hong2025, Kim2026, Cadez2026, dlpb-gfct}.

\section*{Methods}

\subsection*{Holstein--Primakoff transformation}

The Holstein--Primakoff transformation with respect to the N\'eel AFM ground state in Eq.~\eqref{eq:gr_st} is given by
\begin{equation}
\begin{aligned}
S^{X,x}_{i,j} = & \; \frac{\sqrt{2S}}{2}(f_{i,j,X}+f_{i,j,X}^\dagger), \\
S^{X,y}_{i,j} = & \; -\frac{\sqrt{2S}}{2i}(f_{i,j,X}-f_{i,j,X}^\dagger), \\
S^{X,z}_{i,j} = & \; -S + f_{i,j,X}^\dagger f_{i,j,X},
\end{aligned}
\end{equation}
for $X = A, D$, and
\begin{equation}
\begin{aligned}
S^{X,x}_{i,j} = & \; \frac{\sqrt{2S}}{2}(f_{i,j,X}+f_{i,j,X}^\dagger), \\
S^{X,y}_{i,j} = & \; \frac{\sqrt{2S}}{2i}(f_{i,j,X}-f_{i,j,X}^\dagger), \\
S^{X,z}_{i,j} = & \; S - f_{i,j,X}^\dagger f_{i,j,X},
\end{aligned}
\end{equation}
for $X = B, C$. In the main text, we denote the $f_{i,j,X}$ operators as $a_{i,j} = f_{i,j,A}$, $b_{i,j} = f_{i,j,B}$, $c_{i,j} = f_{i,j,C}$, and $d_{i,j} = f_{i,j,D}$.
A magnon on a down-oriented site ($A$, $D$) changes $S^z$ by $+1$, while a magnon on an up-oriented site ($B$, $C$) changes it by $-1$. These local spin changes give the sublattice chirality assignment $\chi_A = \chi_D = +1$, $\chi_B = \chi_C = -1$ of Eq.~\eqref{eq:Q}.

The momentum-space operators are defined with respect to the position $\mathbf R$ of the unit cell $(i,j)$ as
\begin{equation}
f_{\mathbf k, X} = \frac{1}{\sqrt{N_c}} \sum_{\mathbf R}
e^{-i\mathbf k \cdot \mathbf R}\, f_{\mathbf R, X},
\label{eq:fourier}
\end{equation}
where $N_c$ is the number of unit cells and the phase factor does not include the sublattice positions within the cell. In this convention, $h(\mathbf k)$ and $\Delta(\mathbf k)$ take the forms of Eqs.~\eqref{eq:hmatrixelements} and \eqref{eq:deltablock}, and the Zak phases computed below measure the displacement of the Wannier center relative to the cell origin.

\subsection*{Bosonic BdG diagonalization}
The physical magnon excitations are given by the eigenvalues of the dynamical matrix $D(\mathbf k) = \Sigma_3 \mathcal H_{\mathrm{BdG}}(\mathbf k)$. Although $D$ is not Hermitian, its spectrum is guaranteed to be real when $\mathcal H_{\mathrm{BdG}}$ is positive definite~\cite{colpa1978}, and we diagonalize $D(\mathbf k)$ directly as an ordinary eigenvalue problem. The eight eigenvalues appear in $\pm E_n$ pairs, and the positive half $E_1, \ldots, E_4$ constitutes the four magnon bands.
We write the corresponding eigenvectors as $\psi_n = (u_n, v_n)^{\mathsf T}$, where $u_n$ and $v_n$ are the particle and hole components, respectively; the physical modes are selected as those with positive $\Sigma_3$ norm, $\langle \psi_n | \Sigma_3 | \psi_n \rangle > 0$.

\subsection*{Chirality-sector decomposition}

That $Q_{\mathrm{BdG}}$ of Eq.~\eqref{eq:Q} commutes with the dynamical matrix follows from the selectivity of the Holstein--Primakoff channels. The $J_2$ interactions, which connect only parallel-spin pairs, enter the hopping block, so $h(\mathbf k)$ links only sublattices of the same chirality; the $J_1$ interactions, which connect only antiparallel pairs, enter the pairing block, so $\Delta(\mathbf k)$ links only sublattices of opposite chirality. Meanwhile, since $Q$ is diagonal in sublattice space, for an arbitrary matrix $M$ we have, componentwise,
\begin{align}
\big[Q, M\big]_{XY} &= (\chi_X - \chi_Y)\,M_{XY}, \nonumber\\
\big\{Q, M\big\}_{XY} &= (\chi_X + \chi_Y)\,M_{XY}.
\label{eq:QM}
\end{align}
Since $h(\mathbf k)$ has nonvanishing components only for $\chi_X = \chi_Y$ and $\Delta(\mathbf k)$ only for $\chi_X = -\chi_Y$, the corresponding prefactors vanish, and we obtain
\begin{align}
[Q, h(\mathbf k)] = 0, \qquad \{Q, \Delta(\mathbf k)\} = 0.
\label{eq:Qhdelta}
\end{align}
Substituting these into the four blocks of $\mathcal H_{\mathrm{BdG}}$ yields $[Q_{\mathrm{BdG}}, \mathcal H_{\mathrm{BdG}}(\mathbf k)] = 0$; it is the $-Q$ placed on the hole block that cancels the anticommutation of $\Delta$, so that all four blocks of $[Q_{\mathrm{BdG}}, \mathcal H_{\mathrm{BdG}}(\mathbf k)]$ vanish simultaneously. Since $\Sigma_3$ and $Q_{\mathrm{BdG}}$ are both diagonal in Nambu space, they commute with each other, and therefore $[D(\mathbf k), Q_{\mathrm{BdG}}] = 0$.
\subsection*{Sector Zak phase}

For the lower positive-energy band of each sector, we express $u^{(s)}_{\mathbf k}$ in the full Nambu space and normalize it by $\langle u^{(s)}_{\mathbf k}|\Sigma_3|u^{(s)}_{\mathbf k}\rangle=1$. We compute the Zak phase of Eq.~\eqref{eq:zak} by the discrete product formula
\begin{align}
\gamma_i^{(s)} &= -\,\mathrm{Im} \ln \prod_{m}
\frac{M^{(s)}_m}{\big|M^{(s)}_m\big|},
\nonumber\\
M^{(s)}_m &= \big\langle u^{(s)}_{\mathbf k_m} \big|\, \Sigma_3 \,
\big| u^{(s)}_{\mathbf k_{m+1}} \big\rangle,
\label{eq:zakdiscrete}
\end{align}
where $\{\mathbf k_m\}$ are the grid points along a closed cycle in the $i$ direction and the overlaps are taken with the $\Sigma_3$ metric of the bosonic BdG problem. The BZ is discretized on a $41\times41$ grid.

The quantization rests on the product of inversion and complex conjugation, $I\mathcal K$. Since inversion and complex conjugation each send $\mathbf k \to -\mathbf k$, their product leaves every momentum in place, and in this model $(I\mathcal K)^2 = +1$. Within each sector the Bloch states can therefore be chosen real locally in momentum space. Their sign sewing around a closed loop restricts $\gamma_i^{(s)}$ to $0$ or $\pi$; a globally smooth periodic real eigenvector is not required. The $J_1$ pairing term breaks the sublattice symmetry of the SSH chains but preserves $I\mathcal K$, so the quantization survives at $J_1 \neq 0$.

\subsection*{Full-gap phase diagram}

Let $\varepsilon_{s,1}(\mathbf k)\leq\varepsilon_{s,2}(\mathbf k)$ denote the two positive energies in chirality sector $s$. We define
\begin{equation*}
L=\max_{s,\mathbf k}\varepsilon_{s,1}(\mathbf k),\qquad
U=\min_{s,\mathbf k}\varepsilon_{s,2}(\mathbf k).
\end{equation*}
A full bulk gap exists over $(L,U)$ when $L<U$.
We determine the full-gap boundaries analytically by comparing the lower-band energy at $M$ with the upper-band energies at $M$ and $X$ (equivalently $Y$). The band-contact condition at $M$ is
\begin{equation*}
J_2(2\beta-1-\alpha)h_0=J_1^2(\alpha-1)^2,
\end{equation*}
where $h_0$ is the diagonal coefficient in Eq.~\eqref{eq:hmatrixelements}. This condition gives the upper segment of the left full-gap boundary at larger $\beta$, outside the range displayed in Fig.~\ref{fig:oal}(b). Equality between the lower energy at $M$ and the upper energy at $X$ gives
\begin{align*}
\alpha<1:\quad
&J_2(1-\beta)[h_0+J_2(\beta-\alpha)]\\
&\hspace{25mm}=J_1^2(2\alpha-1),\\
\alpha>1:\quad
&J_2(\alpha-\beta)[h_0+J_2(\beta-1)]\\
&\hspace{25mm}=J_1^2\alpha(2-\alpha).
\end{align*}
These conditions give the lower segment of the left boundary and the right boundary in Fig.~\ref{fig:oal}(b), respectively. 
The smaller of the upper energies at $M$ and $X$ selects the corresponding full-gap boundary segment. Supplementary Note 4 derives these conditions from the high-symmetry energies.

The resulting gap/no-gap classification agrees with numerical bulk-extremum results at all 6,561 sampled points in $0\leq\alpha,\beta\leq2$. Gap intervals used to identify in-gap boundary modes are taken from the numerical bulk extrema.

\section*{Data availability}
The data that support the findings of this study are available from the corresponding authors upon reasonable request.

\section*{Code availability}
The code used to compute the magnon spectra, Zak phases, and finite-system modes is available from the corresponding authors upon reasonable request.

\section*{Author contributions}
C.K. performed the calculations. K.-M.K. and H.C.P. conceived and supervised the project. All authors discussed the results and wrote the manuscript.
\\
\section*{Competing interests}
The authors declare no competing interests.

\begin{acknowledgements}
This work is supported by the National Research Foundation of Korea (NRF) funded by the Korean government (Ministry of Science and ICT, MSIT) (No. RS-2026-25499525, No. RS-2023-00278511, No. RS-2025-02315685), by Creation of the quantum information science R\&D ecosystem (based on human resources) through the National Research Foundation of Korea (NRF) funded by the Korea government (Ministry of Science and ICT (MSIT)) (No. RS-2023-00256050), by QuantERA ENTUNE (NRF, No. RS-2026-25468343), and co-funded by the European Commission (No. 101212998). K.-M. K. was supported by an appointment to the JRG Program at the APCTP through the Science and Technology Promotion Fund and Lottery Fund of the Korean Government, the Korean Local Governments (Gyeongsangbuk-do Province and Pohang City). 
\end{acknowledgements}

\bibliography{references}

@article{chumak2015,
  author  = {Chumak, A. V. and Vasyuchka, V. I. and Serga, A. A. and Hillebrands, B.},
  title   = {Magnon spintronics},
  journal = {Nat. Phys.},
  volume  = {11},
  pages   = {453--461},
  year    = {2015},
  doi     = {10.1038/nphys3347}
}

@article{pirro2021,
  author  = {Pirro, Philipp and Vasyuchka, Vitaliy I. and Serga, Alexander A. and Hillebrands, Burkard},
  title   = {Advances in coherent magnonics},
  journal = {Nat. Rev. Mater.},
  volume  = {6},
  pages   = {1114--1135},
  year    = {2021},
  doi     = {10.1038/s41578-021-00332-w}
}

@article{baltz2018,
  author  = {Baltz, V. and Manchon, A. and Tsoi, M. and Moriyama, T. and Ono, T. and Tserkovnyak, Y.},
  title   = {Antiferromagnetic spintronics},
  journal = {Rev. Mod. Phys.},
  volume  = {90},
  pages   = {015005},
  year    = {2018},
  doi     = {10.1103/RevModPhys.90.015005}
}

@article{jungwirth2016,
  author  = {Jungwirth, T. and Marti, X. and Wadley, P. and Wunderlich, J.},
  title   = {Antiferromagnetic spintronics},
  journal = {Nat. Nanotechnol.},
  volume  = {11},
  pages   = {231--241},
  year    = {2016},
  doi     = {10.1038/nnano.2016.18}
}

@article{keffer1952,
  author  = {Keffer, F. and Kittel, C.},
  title   = {Theory of Antiferromagnetic Resonance},
  journal = {Phys. Rev.},
  volume  = {85},
  pages   = {329--337},
  year    = {1952},
  doi     = {10.1103/PhysRev.85.329}
}

@article{cheng2016,
  author  = {Cheng, Ran and Okamoto, Satoshi and Xiao, Di},
  title   = {Spin {Nernst} Effect of Magnons in Collinear Antiferromagnets},
  journal = {Phys. Rev. Lett.},
  volume  = {117},
  pages   = {217202},
  year    = {2016},
  doi     = {10.1103/PhysRevLett.117.217202}
}

@article{zyuzin2016,
  author  = {Zyuzin, Vladimir A. and Kovalev, Alexey A.},
  title   = {Magnon Spin {Nernst} Effect in Antiferromagnets},
  journal = {Phys. Rev. Lett.},
  volume  = {117},
  pages   = {217203},
  year    = {2016},
  doi     = {10.1103/PhysRevLett.117.217203}
}

@article{smejkal2022a,
  author  = {{\v{S}}mejkal, Libor and Sinova, Jairo and Jungwirth, Tomas},
  title   = {Beyond Conventional Ferromagnetism and Antiferromagnetism: A Phase with Nonrelativistic Spin and Crystal Rotation Symmetry},
  journal = {Phys. Rev. X},
  volume  = {12},
  pages   = {031042},
  year    = {2022},
  doi     = {10.1103/PhysRevX.12.031042}
}

@article{smejkal2022b,
  author  = {{\v{S}}mejkal, Libor and Sinova, Jairo and Jungwirth, Tomas},
  title   = {Emerging Research Landscape of Altermagnetism},
  journal = {Phys. Rev. X},
  volume  = {12},
  pages   = {040501},
  year    = {2022},
  doi     = {10.1103/PhysRevX.12.040501}
}

@article{smejkal2023magnon,
  author  = {{\v{S}}mejkal, Libor and Marmodoro, Alberto and Ahn, Kyo-Hoon and Gonz{\'a}lez-Hern{\'a}ndez, Rafael and Turek, Ilja and Mankovsky, Sergiy and Ebert, Hubert and D'Souza, Sunil W. and {\v{S}}ipr, Ond{\v{r}}ej and Sinova, Jairo and Jungwirth, Tomas},
  title   = {Chiral Magnons in Altermagnetic {RuO$_2$}},
  journal = {Phys. Rev. Lett.},
  volume  = {131},
  pages   = {256703},
  year    = {2023},
  doi     = {10.1103/PhysRevLett.131.256703}
}

@article{brekke2023,
  author  = {Brekke, Bj{\o}rnulf and Brataas, Arne and Sudb{\o}, Asle},
  title   = {Two-dimensional altermagnets: Superconductivity in a minimal microscopic model},
  journal = {Phys. Rev. B},
  volume  = {108},
  pages   = {224421},
  year    = {2023},
  doi     = {10.1103/PhysRevB.108.224421}
}

@article{mnteINS2024,
  author  = {Liu, Zheyuan and Ozeki, Makoto and Asai, Shinichiro and Itoh, Shinichi and Masuda, Takatsugu},
  title   = {Chiral Split Magnon in Altermagnetic {MnTe}},
  journal = {Phys. Rev. Lett.},
  volume  = {133},
  pages   = {156702},
  year    = {2024},
  doi     = {10.1103/PhysRevLett.133.156702}
}

@article{sun2025hematite,
  author  = {Sun, Qiyang and Guo, Jiasen and Wang, Dan and Abernathy, Douglas L. and Tian, Wei and Li, Chen},
  title   = {Observation of Chiral Magnon Band Splitting in Altermagnetic Hematite},
  journal = {Phys. Rev. Lett.},
  volume  = {135},
  pages   = {186703},
  year    = {2025},
  doi     = {10.1103/7yhz-jptc}
}

@misc{crsbmagnon2026,
  author        = {Singh, Ashutosh K. and Heinsdorf, Niclas and Mancilla, Abraham A. and Bannies, J{\"o}rn and Maity, Avishek and Kolesnikov, Alexander I. and Matsuda, Masaaki and Stone, Matthew B. and Franz, Marcel and Gaudet, Jonathan and Hallas, Alannah M.},
  title         = {Coherent high-velocity chiral magnons in the metallic altermagnet {CrSb}},
  year          = {2026},
  eprint        = {2511.16086},
  archivePrefix = {arXiv},
  primaryClass  = {cond-mat.str-el},
  url           = {https://arxiv.org/abs/2511.16086}
}

@article{shindou2013,
  author  = {Shindou, Ryuichi and Matsumoto, Ryo and Murakami, Shuichi and Ohe, Jun-ichiro},
  title   = {Topological chiral magnonic edge mode in a magnonic crystal},
  journal = {Phys. Rev. B},
  volume  = {87},
  pages   = {174427},
  year    = {2013},
  doi     = {10.1103/PhysRevB.87.174427}
}

@article{mook2014,
  author  = {Mook, Alexander and Henk, J{\"u}rgen and Mertig, Ingrid},
  title   = {Edge states in topological magnon insulators},
  journal = {Phys. Rev. B},
  volume  = {90},
  pages   = {024412},
  year    = {2014},
  doi     = {10.1103/PhysRevB.90.024412}
}

@article{mcclarty2022,
  author  = {McClarty, Paul A.},
  title   = {Topological Magnons: A Review},
  journal = {Annu. Rev. Condens. Matter Phys.},
  volume  = {13},
  pages   = {171--190},
  year    = {2022},
  doi     = {10.1146/annurev-conmatphys-031620-104715}
}

@article{onose2010,
  author  = {Onose, Y. and Ideue, T. and Katsura, H. and Shiomi, Y. and Nagaosa, N. and Tokura, Y.},
  title   = {Observation of the Magnon {Hall} Effect},
  journal = {Science},
  volume  = {329},
  pages   = {297--299},
  year    = {2010},
  doi     = {10.1126/science.1188260}
}

@article{chisnell2015,
  author  = {Chisnell, R. and Helton, J. S. and Freedman, D. E. and Singh, D. K. and Bewley, R. I. and Nocera, D. G. and Lee, Y. S.},
  title   = {Topological Magnon Bands in a Kagome Lattice Ferromagnet},
  journal = {Phys. Rev. Lett.},
  volume  = {115},
  pages   = {147201},
  year    = {2015},
  doi     = {10.1103/PhysRevLett.115.147201}
}

@article{chen2018cri3,
  author  = {Chen, Lebing and Chung, Jae-Ho and Gao, Bin and Chen, Tong and Stone, Matthew B. and Kolesnikov, Alexander I. and Huang, Qingzhen and Dai, Pengcheng},
  title   = {Topological Spin Excitations in Honeycomb Ferromagnet {CrI$_3$}},
  journal = {Phys. Rev. X},
  volume  = {8},
  pages   = {041028},
  year    = {2018},
  doi     = {10.1103/PhysRevX.8.041028}
}

@article{zhang2026magnonedge,
  author  = {Zhang, Jihai and Zhang, Meng-Han and Li, Peigen and Liu, Zizhao and Tao, Ye and Wang, Hongkun and Yao, Dao-Xin and Guo, Donghui and Zhong, Dingyong},
  title   = {Observation of Topological Magnon Edge States},
  journal = {ACS Nano},
  volume  = {20},
  pages   = {700--708},
  year    = {2026},
  doi     = {10.1021/acsnano.5c14794}
}

@misc{kim2022moire,
  author        = {Kim, Kyoung-Min and Kiem, Do Hoon and Bednik, Grigory and Han, Myung Joon and Park, Moon Jip},
  title         = {Theory of Moir{\'e} Magnets and Topological Magnons: Applications to Twisted Bilayer {CrI$_3$}},
  year          = {2022},
  eprint        = {2206.05264},
  archivePrefix = {arXiv},
  primaryClass  = {cond-mat.mes-hall},
  url           = {https://arxiv.org/abs/2206.05264}
}

@article{Kim2024,
  author  = {Kim, Kyoung-Min and Kiem, Do Hoon and Bednik, Grigory and Han, Myung Joon and Park, Moon Jip},
  title   = {Ab Initio Spin {Hamiltonian} and Topological Noncentrosymmetric Magnetism in Twisted Bilayer {CrI$_3$}},
  journal = {Nano Lett.},
  volume  = {23},
  pages   = {6088--6094},
  year    = {2023},
  doi     = {10.1021/acs.nanolett.3c01529}
}

@article{hirosawa2020,
  author  = {Hirosawa, Tomoki and D{\'\i}az, Sebasti{\'a}n A. and Klinovaja, Jelena and Loss, Daniel},
  title   = {Magnonic Quadrupole Topological Insulator in Antiskyrmion Crystals},
  journal = {Phys. Rev. Lett.},
  volume  = {125},
  pages   = {207204},
  year    = {2020},
  doi     = {10.1103/PhysRevLett.125.207204}
}

@article{mook2021hinge,
  author  = {Mook, Alexander and D{\'\i}az, Sebasti{\'a}n A. and Klinovaja, Jelena and Loss, Daniel},
  title   = {Chiral hinge magnons in second-order topological magnon insulators},
  journal = {Phys. Rev. B},
  volume  = {104},
  pages   = {024406},
  year    = {2021},
  doi     = {10.1103/PhysRevB.104.024406}
}

@article{guo2025hoti,
  author  = {Guo, Xuan and Zhang, Meng-Han and Yao, Dao-Xin},
  title   = {Higher-Order Topological States in Chiral Split Magnons of Honeycomb Altermagnets},
  journal = {Chin. Phys. Lett.},
  volume  = {42},
  pages   = {120703},
  year    = {2025},
  doi     = {10.1088/0256-307X/42/12/120703}
}

@article{khatua2025,
  author  = {Khatua, S. and Kravchuk, V. P. and Yershov, K. V. and van den Brink, J.},
  title   = {Magnon topology driven by altermagnetism},
  journal = {Phys. Rev. B},
  volume  = {112},
  pages   = {214422},
  year    = {2025},
  doi     = {10.1103/xg1x-sj4c}
}

@article{zhang2024altermagnon,
  author  = {Zhang, Meng-Han and Xiao, Lu and Yao, Dao-Xin},
  title   = {Topological magnons in a collinear altermagnet},
  journal = {Sci. Bull.},
  volume  = {71},
  pages   = {4107},
  year    = {2026},
  doi     = {10.1016/j.scib.2026.07.033}
}

@article{bendin2026,
  author  = {Bendin, Hannah and Mook, Alexander and Mertig, Ingrid and Neumann, Robin R.},
  title   = {$d$-Wave Phonon Angular Momentum Texture in Altermagnets by Magnon-Phonon Hybridization},
  journal = {Phys. Rev. Lett.},
  volume  = {137},
  pages   = {056701},
  year    = {2026},
  doi     = {10.1103/r43h-ch8r}
}

@article{su1979,
  author  = {Su, W. P. and Schrieffer, J. R. and Heeger, A. J.},
  title   = {Solitons in Polyacetylene},
  journal = {Phys. Rev. Lett.},
  volume  = {42},
  pages   = {1698--1701},
  year    = {1979},
  doi     = {10.1103/PhysRevLett.42.1698}
}

@article{li2021magnonssh,
  author  = {Li, Yu-Hang and Cheng, Ran},
  title   = {Magnonic {Su-Schrieffer-Heeger} model in honeycomb ferromagnets},
  journal = {Phys. Rev. B},
  volume  = {103},
  pages   = {014407},
  year    = {2021},
  doi     = {10.1103/PhysRevB.103.014407}
}

@article{sorn2025,
  author  = {Sorn, Sopheak},
  title   = {Antichiral surface states and {Su-Schrieffer-Heeger} physics in rutile altermagnets},
  journal = {Phys. Rev. B},
  volume  = {111},
  pages   = {L161109},
  year    = {2025},
  doi     = {10.1103/PhysRevB.111.L161109}
}

@misc{chen2026ssh,
  author        = {Chen, Rui and Zhou, Bin and Xu, Dong-Hui},
  title         = {Topological surface altermagnets in {SSH}-stacked magnetic layers},
  year          = {2026},
  eprint        = {2608.07099},
  archivePrefix = {arXiv},
  primaryClass  = {cond-mat.mes-hall},
  url           = {https://arxiv.org/abs/2608.07099}
}

@article{zak1989,
  author  = {Zak, J.},
  title   = {Berry's phase for energy bands in solids},
  journal = {Phys. Rev. Lett.},
  volume  = {62},
  pages   = {2747--2750},
  year    = {1989},
  doi     = {10.1103/PhysRevLett.62.2747}
}

@article{kingsmith1993,
  author  = {King-Smith, R. D. and Vanderbilt, David},
  title   = {Theory of polarization of crystalline solids},
  journal = {Phys. Rev. B},
  volume  = {47},
  pages   = {1651--1654},
  year    = {1993},
  doi     = {10.1103/PhysRevB.47.1651}
}

@article{bradlyn2017,
  author  = {Bradlyn, Barry and Elcoro, L. and Cano, Jennifer and Vergniory, M. G. and Wang, Zhijun and Felser, C. and Aroyo, M. I. and Bernevig, B. Andrei},
  title   = {Topological quantum chemistry},
  journal = {Nature},
  volume  = {547},
  pages   = {298--305},
  year    = {2017},
  doi     = {10.1038/nature23268}
}

@article{benalcazar2017science,
  author  = {Benalcazar, Wladimir A. and Bernevig, B. Andrei and Hughes, Taylor L.},
  title   = {Quantized electric multipole insulators},
  journal = {Science},
  volume  = {357},
  pages   = {61--66},
  year    = {2017},
  doi     = {10.1126/science.aah6442}
}

@article{benalcazar2017prb,
  author  = {Benalcazar, Wladimir A. and Bernevig, B. Andrei and Hughes, Taylor L.},
  title   = {Electric multipole moments, topological multipole moment pumping, and chiral hinge states in crystalline insulators},
  journal = {Phys. Rev. B},
  volume  = {96},
  pages   = {245115},
  year    = {2017},
  doi     = {10.1103/PhysRevB.96.245115}
}

@article{xie2021,
  author  = {Xie, Biye and Wang, Hai-Xiao and Zhang, Xiujuan and Zhan, Peng and Jiang, Jian-Hua and Lu, Minghui and Chen, Yan-Feng},
  title   = {Higher-order band topology},
  journal = {Nat. Rev. Phys.},
  volume  = {3},
  pages   = {520--532},
  year    = {2021},
  doi     = {10.1038/s42254-021-00323-4}
}

@article{ahn2018,
  author  = {Ahn, Junyeong and Kim, Dongwook and Kim, Youngkuk and Yang, Bohm-Jung},
  title   = {Band Topology and Linking Structure of Nodal Line Semimetals with {$\mathbb{Z}_2$} Monopole Charges},
  journal = {Phys. Rev. Lett.},
  volume  = {121},
  pages   = {106403},
  year    = {2018},
  doi     = {10.1103/PhysRevLett.121.106403}
}

@article{ahn2019sw,
  author  = {Ahn, Junyeong and Park, Sungjoon and Kim, Dongwook and Kim, Youngkuk and Yang, Bohm-Jung},
  title   = {{Stiefel--Whitney} classes and topological phases in band theory},
  journal = {Chin. Phys. B},
  volume  = {28},
  pages   = {117101},
  year    = {2019},
  doi     = {10.1088/1674-1056/ab4d3b}
}

@article{holstein1940,
  author  = {Holstein, T. and Primakoff, H.},
  title   = {Field Dependence of the Intrinsic Domain Magnetization of a Ferromagnet},
  journal = {Phys. Rev.},
  volume  = {58},
  pages   = {1098--1113},
  year    = {1940},
  doi     = {10.1103/PhysRev.58.1098}
}

@article{colpa1978,
  author  = {Colpa, J. H. P.},
  title   = {Diagonalization of the quadratic boson {Hamiltonian}},
  journal = {Physica A},
  volume  = {93},
  pages   = {327--353},
  year    = {1978},
  doi     = {10.1016/0378-4371(78)90160-7}
}

@article{cui2026twisted,
  author  = {Cui, Qirui and Bai, Xiaocheng and Ge, Yuqing and Edstr{\"o}m, Alexander and Li, Cong and Sassa, Yasmine and Song, Cheng and Wang, Kaiyou and Delin, Anna},
  title   = {Altermagnetic Magnons in Twisted van der {Waals} Antiferromagnets},
  journal = {Nano Lett.},
  volume  = {26},
  pages   = {5078--5085},
  year    = {2026},
  doi     = {10.1021/acs.nanolett.6c00198}
}

@article{PhysRevB.108.184505,
  author  = {Zhu, Di and Zhuang, Zheng-Yang and Wu, Zhigang and Yan, Zhongbo},
  title   = {Topological superconductivity in two-dimensional altermagnetic metals},
  journal = {Phys. Rev. B},
  volume  = {108},
  pages   = {184505},
  year    = {2023},
  doi     = {10.1103/PhysRevB.108.184505}
}

@article{Hong2025,
  author  = {Hong, SeungBeom and Park, Moon Jip and Kim, Kyoung-Min},
  title   = {Unconventional $p$-wave and finite-momentum superconductivity induced by altermagnetism through the formation of {Bogoliubov} {Fermi} surface},
  journal = {Phys. Rev. B},
  volume  = {111},
  pages   = {054501},
  year    = {2025},
  doi     = {10.1103/PhysRevB.111.054501}
}

@article{dlpb-gfct,
  author  = {Wu, Yi-Ming and Wang, Yuxuan and Fernandes, Rafael M.},
  title   = {Intra-Unit-Cell Singlet Pairing Mediated by Altermagnetic Fluctuations},
  journal = {Phys. Rev. Lett.},
  volume  = {135},
  pages   = {156001},
  year    = {2025},
  doi     = {10.1103/dlpb-gfct}
}

@misc{Kim2026,
  author        = {Kim, Kyoung-Min and Sim, Gibaik and Park, Moon Jip},
  title         = {Topological {Ising} superconductivity in two-dimensional $p$-wave magnet},
  year          = {2026},
  eprint        = {2605.01686},
  archivePrefix = {arXiv},
  primaryClass  = {cond-mat.str-el},
  url           = {https://arxiv.org/abs/2605.01686}
}

@misc{Cadez2026,
  author        = {{\v{C}}ade{\v{z}}, Tilen and Sunanta, Abraham Nathan and Kim, Kyoung-Min},
  title         = {Emergence of chiral $p$-wave and $d$-wave states in $g$-wave altermagnets},
  year          = {2026},
  eprint        = {2602.22736},
  archivePrefix = {arXiv},
  primaryClass  = {cond-mat.supr-con},
  url           = {https://arxiv.org/abs/2602.22736}
}

@misc{feng2026ssh,
  author        = {Feng, Kunyuan and Liu, Xibin and Liu, Chenchen and Liu, Siyuan and Guan, Lixiu and Liu, Xiaobiao and Peeters, Fran\c{c}ois M. and Li, Linyang},
  title         = {Coupled anisotropic weak topological states and {F}loquet mixed-parity altermagnetism in two-dimensional {S}u--{S}chrieffer--{H}eeger models},
  year          = {2026},
  eprint        = {2608.27329},
  archivePrefix = {arXiv},
  primaryClass  = {cond-mat.mtrl-sci},
  url           = {https://arxiv.org/abs/2608.27329}
}

@article{keagy2025,
  author  = {Keagy, Josiah and Liu, Haoyu and Tang, Junyu and Tan, Weilun and Yuan, Wei and Mahesh, Sumukh and Cheng, Ran and Shi, Jing},
  title   = {Disorder-induced suppression of antiferromagnetic magnon transport in {Cr$_2$O$_3$}},
  journal = {Phys. Rev. Appl.}, volume = {24}, pages = {L011005}, year = {2025}, doi = {10.1103/xchp-1121}
}

@article{liu2017zeroberry,
  author  = {Liu, Feng and Wakabayashi, Katsunori},
  title   = {Novel Topological Phase with a Zero {Berry} Curvature},
  journal = {Phys. Rev. Lett.},
  volume  = {118},
  pages   = {076803},
  year    = {2017},
  doi     = {10.1103/PhysRevLett.118.076803}
}

@article{liu2026switchable,
  author  = {Liu, Zheyuan and Kikuchi, Hodaka and Wei, Zijun and Asai, Shinichiro and Enderle, Mechthild and Hansen, Ursula B. and Garlea, Vasile O. and Le, Manh D. and Nilsen, G{\o}ran J. and Zaliznyak, Igor A. and Masuda, Takatsugu},
  title   = {Observation of Switchable Chiral Magnons in an Altermagnet},
  journal = {Phys. Rev. Lett.},
  volume  = {136},
  pages   = {236705},
  year    = {2026},
  doi     = {10.1103/m8lc-f8gk}
}

\end{document}